\documentclass[12pt]{article}

\usepackage[margin=1in]{geometry}
\usepackage[round]{natbib}
\usepackage{setspace}
\usepackage{lineno}
\usepackage{etoolbox}
\newcommand*\linenomathpatch[1]{%
  \expandafter\pretocmd\csname #1\endcsname {\linenomath}{}{}%
  \expandafter\pretocmd\csname #1*\endcsname{\linenomath}{}{}%
  \expandafter\apptocmd\csname end#1\endcsname {\endlinenomath}{}{}%
  \expandafter\apptocmd\csname end#1*\endcsname{\endlinenomath}{}{}%
}
\usepackage{rotating}
\usepackage{graphicx}
\usepackage{amsmath}
\usepackage{array}
\usepackage[colorlinks=true, citecolor=blue, linkcolor=blue, urlcolor=blue]{hyperref}
\usepackage{xcolor}

\linenomathpatch{equation}
\linenomathpatch{align}

\title{Modeling the salient physics of seismic site response: limits of current idealizations and an alternative prediction paradigm}

\author{Brendon~A.~Bradley$^{1*}$, Brady~R.~Cox$^{2}$, Ellen~M.~Rathje$^{3}$,\\ Felipe~Kuncar$^{1}$, and Christopher~A.~de~la~Torre$^{1}$\\[6pt]
\small $^{1}$Department of Civil and Environmental Engineering,\\ \small University of Canterbury, Christchurch, New Zealand\\[3pt]
\small $^{2}$Department of Civil and Environmental Engineering,\\ \small Utah State University, Logan, Utah, USA\\[3pt]
\small $^{3}$Department of Civil, Architectural and Environmental Engineering,\\ \small The University of Texas at Austin, USA\\[3pt]
\small $^{*}$\texttt{brendon.bradley@canterbury.ac.nz}}

\date{Preprint submitted to \emph{Earthquake Spectra}, December 2026. This version has not been peer reviewed.}

\begin{document}

\maketitle

\begin{abstract}
Although conventional site response analysis has proliferated into linear, equivalent-linear, and nonlinear total- and effective-stress methods, implemented across dozens of verified codes, these methods typically share a single wave-propagation idealization, namely horizontally polarized shear (SH) plane waves propagating vertically through a laterally homogeneous, horizontally layered medium (SH1D).
Two decades of downhole array validation indicate that, at small-to-moderate strains, the resulting predictive biases are largely insensitive to constitutive model sophistication.
It is argued that, in this regime, predictive capability is bound by two structural constraints rather than by constitutive refinement.
The first is the one-dimensional input wavefield and the one-dimensional layered material representation that the idealization imposes by construction.
The second is the conventional downhole array validation paradigm, in which the downhole recording, an inseparable superposition of up- and downgoing waves, is treated as a known input. Consequently, the fraction of sites assessed as amenable to one-dimensional analysis ranges from 17\% to 69\% between two criteria applied to the same sites, depending principally on how the criteria address downgoing-wave artifacts, and from approximately 7\% to 69\% across studies.
Analyses that relax the SH1D assumptions can reproduce observed apparent damping and scattering phenomena at some sites, but encounter unresolved difficulties in boundary conditions and in the specification of arbitrarily complex incident wavefields at truncated model boundaries.
A reconceptualization is therefore proposed in which the earthquake source is encapsulated within the simulation domain, both the surface and subsurface sensors of the downhole array become prediction targets of a single forward model chain, and the differential residual between surface and downhole predictions serves as the validation observable.
Four near-term actions are proposed to advance the representation of the wavefield, material characterization, and validation infrastructure on which site response prediction within this paradigm depends.
\end{abstract}

\noindent\textbf{Keywords:} site response; downhole arrays; validation; ground motion simulation; domain reduction method

\section{Introduction}\label{sec:intro}
The modification of seismic waves by the geologic materials in the upper tens to hundreds of meters of the Earth's crust, seismic site response, is among the largest and most spatially variable influences on the ground motions experienced by built infrastructure.
Amplification of soil-site motions relative to nearby rock reaches factors on the order of ten in unfavorable circumstances \citep[e.g.,][]{BorcherdtGlassmoyer1992, Boore2004}.
Its quantification is consequently embedded throughout seismic hazard analysis and performance-based earthquake engineering: as site terms within empirical ground motion models \citep[e.g.,][]{SeyhanStewart2014, Pilz2025}; site-class amplification factors in design standards \citep[e.g.,][]{Borcherdt1994}; site treatment within physics-based ground motion simulation \citep[e.g.,][]{GravesPitarka2010, delaTorre2020}; and site-specific ground response analyses for critical facilities and geotechnical systems \citep[e.g.,][]{Stewart2014, Kottke2026}.
In each case the prediction is quantitative, with a stated bias and dispersion.

Two decades ago, \citet{Boore2004} posed the question ``Can site response be predicted?'', and answered, in effect, ``it depends'' --- on what kind of site response is to be predicted, and to what accuracy.
Predictions of the average response of classes of sites, aggregated over many earthquakes, were shown to be achievable with useful certainty.
Site-specific, earthquake-specific predictions, precisely those required for critical structures, were shown to be limited by site-to-site and event-to-event variability that detailed geotechnical characterization did not appreciably reduce.
In the intervening two decades the observational basis for confronting this question has expanded enormously, most notably through validation studies at downhole (vertical) seismometer arrays, which record ground motion simultaneously at the surface and at depth, in Japan \citep{Thompson2009, Thompson2012, Kaklamanos2013, KaklamanosBradley2018}, California \citep{Afshari2019, delaTorre2022b}, and Taiwan \citep{Kuo2018}, and in studies combining arrays from several regions \citep{ZalachorisRathje2015, TaoRathje2020tax, Pretell2023}.
This paper contends that the resulting evidence leaves Boore's assessment essentially intact, and that the reasons are now understood well enough to indicate how it can be changed.

The apparent paradox that motivates this paper is the contrast between the methodological proliferation of site response analysis and the invariance of its underlying idealization.
Recent decades have produced linear, equivalent-linear, and nonlinear total-stress and effective-stress sets of methods \citep[e.g.,][]{IdrissSeed1968, Schnabel1972, PhillipsHashash2009}, implemented across dozens of codes and verified against exact solutions and one another \citep{Kwok2007, Stewart2008}.
Yet, as summarized in Section~\ref{sec:sh1d}, these methods share, almost without exception, a single wave-propagation idealization when applied to site response analysis and its validation.
That idealization assumes horizontally polarized shear (SH) plane waves propagating vertically through a laterally homogeneous, horizontally layered medium, and is referred to here, following \citet{Thompson2009}, as SH1D.
Two- and three-dimensional analyses are commonplace for dams, slopes, foundations, and soil--structure systems, but they have rarely been used to predict site response and validate it against recordings, which is the concern here.
The validation evidence indicates that, at small-to-moderate strains, the predictive biases of SH1D analyses are, in aggregate, largely insensitive to the choice of constitutive representation \citep[e.g.,][]{KaklamanosBradley2018, Kaklamanos2020}.
Naturally, at larger strains, and particularly at soft sites, the choice of constitutive model and of modulus reduction relationship matters substantially \citep{Kaklamanos2013, ZalachorisRathje2015}, as 30-year-old nonlinear effective-stress analyses of Treasure Island already showed \citep{Finn1993}.
Code-to-code variability within the shared idealization is also non-trivial \citep{Regnier2016, Regnier2018}.
Together these observations suggest that, in the small-to-moderate strain regime, the binding constraint on predictive capability lies in the SH1D idealization, and in the manner in which predictions are validated, more than in constitutive sophistication.

This paper accordingly advances two connected arguments.
The first concerns the modeled physics.
Substantive improvement requires confronting the three generalizations that separate the SH1D idealization from a general treatment: the input wavefield, which is neither vertically incident nor unidirectional; the material representation, whose lateral heterogeneity scatters that wavefield \citep[e.g.,][]{Thompson2009, delaTorre2022} and induces the apparent damping that its neglect requires \citep{TaoRathje2019}; and the constitutive response, which is multi-axial.
The natural route is a staged progression toward three-dimensional site response analysis, in which two-dimensional analysis is an instructive but ultimately intermediate step \citep[e.g.,][]{delaTorre2022, HallalCox2023, delaTorre2026}.
The second argument concerns the observations against which any such improvement must be judged.
The conventional use of downhole arrays, in which the downhole recording is treated as a known input motion, is structurally compromised by the inseparability of up- and downgoing waves at the downhole sensor \citep{TaoRathje2020}.
It is argued that a new validation paradigm is required, in which the array becomes a differential prediction target within simulations that encapsulate the earthquake source.
The components of that construction now exist in regional-scale simulation coupled to local models via the domain reduction method (DRM) \citep{Bielak2003, McCallen2022}.
Validations of regional simulations against recorded surface motions are now numerous \citep[e.g.,][]{GravesPitarka2010}, and share the source-encapsulating construction.
The two halves of the proposed paradigm each have precedents.
One is the coupled simulation and statistical partitioning of site-specific residuals of \citet{delaTorre2020}, since extended to 38 sites in Canterbury and Wellington by \citet{Kuncar2025b}; the other is the prediction of surface-to-downhole transfer functions from three-dimensional simulations at two arrays by \citet{Hu2021}.
However, no study yet combines a source-encapsulating simulation, a multi-dimensional local model coupled through the domain reduction method, and a differential observable at a vertical array.
Although the use of SH1D and downhole array validation can be considered independently, they share a single root --- the decomposition of the observed wavefield into a known input and a one-dimensional response model --- and permit a single resolution.

The scope of the paper is deliberately restricted, in the main, to small-to-moderate levels of material strain, taken here as peak shear strains below approximately 0.1\%, beyond which the short-period bias of equivalent-linear and nonlinear analyses grows with strain \citep{Kaklamanos2013, ZalachorisRathje2015}.
This restriction is not a judgment that large-strain phenomena are unimportant.
It is a recognition that predictive capability has not yet been demonstrated even in the linear to weakly nonlinear regime, which constitutes a strict subset of the physics of the general problem, and that demonstrating it there is a prerequisite for assessing the probabilistic predictive capability of large-strain site response.
This scoping boundary is discussed further later in the paper.

The remainder of the paper is organized as follows.
Section~\ref{sec:sh1d} summarizes the SH1D idealization, the basis of its ubiquity, and the three generalizations needed to move beyond it.
Section~\ref{sec:evidence} reviews the aggregate evidence of SH1D predictive limits from two decades of downhole-array validation.
Section~\ref{sec:arrays} then examines the validation instrument, and concludes that the conventional downhole-as-input paradigm can diagnose these limits but cannot discriminate among the remedies proposed for them.
Section~\ref{sec:relaxations} reviews the multi-dimensional analyses that relax the SH1D assumptions attempted to date and the structural difficulties (boundary conditions and wavefield specification) that they encounter.
Section~\ref{sec:newparadigm} presents the proposed new paradigm for using downhole array observations, its anticipated limitations, and its extension toward large strain.
Section~\ref{sec:conclusions} offers concluding remarks and near-term actions.

\section{The SH1D paradigm: formulation, ubiquity, and the generalizations needed to move beyond it}\label{sec:sh1d}
\subsection{Physical basis and historical genesis}\label{sec:sh1d:genesis}

The one-dimensional idealization is not arbitrary. Because shear rigidity, and hence shear-wave velocity, generally decreases toward the ground surface, upward-propagating body waves refract progressively toward vertical incidence in accordance with Snell's law.
For the horizontal components of motion, the transient S-wavefield arriving in the shallowest tens of meters is therefore plausibly idealized as horizontally polarized and vertically propagating, a configuration for which the wave equation in a horizontally layered viscoelastic medium enables an analytical solution.

It is instructive to recall, however, that the modern ubiquity of this idealization owes as much to its historical genesis as to this physical argument.
The formulation was operationalized for earthquake engineering by \citet{IdrissSeed1968}.
Together with the equivalent-linear (EQL) treatment of inelastic soil behavior subsequently embodied in the program SHAKE \citep{Schnabel1972}, this extended the linear viscoelastic solution to the strong shaking levels at which such an idealization is no longer suitable.
Notably, the original motivation of this line of work was substantially geotechnical, namely the computation of induced shear stresses and strains within the profile and the assessment of liquefaction triggering.
It predates the emergence of engineering seismology's systematic concern with how near-surface conditions modify ground motion amplitudes, which developed in parallel through empirical studies of local geological effects.

Consequently, when site amplification became the object of prediction, one-dimensional analysis was already the established modeling instrument of the profession.
Demonstrations of soft-soil amplification in the 1989 Loma Prieta earthquake, most prominently the comparison of Treasure Island and adjacent rock recordings in the San Francisco Bay region \citep{BorcherdtGlassmoyer1992}, appeared to confirm its adequacy for that purpose.
For example, \citet{Finn1993} illustrated that a one-dimensional column at Treasure Island, excited by the rock motions recorded at Yerba Buena Island approximately 2~km away, reproduced the recorded surface accelerations and response spectra well in the transverse direction, and in the radial direction except in the period ranges 0.8--1.2~s and 1.4--2.2~s (frequencies below 1.25~Hz), with a nonlinear effective-stress formulation improving upon the equivalent-linear result at the periods most affected by the liquefaction observed at the site.
The discrepancies that remained were attributed by those authors not to constitutive representation but to the low coherence between the Treasure Island and Yerba Buena motions, that is, to the input excitation.
However, subsequent work by \citet{Baise2003} at the same site showed the importance of two-dimensional effects. They showed that no one-dimensional model reproduces the late-arriving energy in the Treasure Island recordings.
More recently, \citet{HallalCox2021, HallalCox2023} found that the geologic structure influencing the response extends over approximately 1~km, as Sections~\ref{sec:arrays} and~\ref{sec:relaxations} develop.
Despite these few examples of the importance of non-SH1D effects, the stage was thus set for the widespread adoption of SH1D analysis for amplitude prediction.
Systematic investigation of its bias and variance relative to observations was subsequently undertaken through the implementation-guidance and benchmarking studies discussed below \citep{Kwok2007, Stewart2008, Regnier2016} and the array-based validation literature reviewed in Section~\ref{sec:evidence}.

\subsection{The basis of its ubiquity}\label{sec:sh1d:ubiquity}

The ubiquity of SH1D analysis is attributable to at least four mutually reinforcing factors.
The first is analytical tractability. The reduction to a single spatial coordinate permits closed-form transfer functions in the linear case, a computational cost that is negligible by contemporary standards, and a framework for interpreting site response in terms of familiar concepts such as site period, amplification factor, and resonance.
The second is efficient site characterization. A single measured $V_s$ profile at a single location remains the standard product of geotechnical site investigation, and the SH1D idealization is the analysis that such a product supports without further assumption.
The spatially variable characterization required by any multi-dimensional alternative has historically been considerably more demanding, although this is a situation that has shifted materially in recent years \citep{HallalCox2021}.

The third factor is methodological and institutional inertia. Dozens of codes have been developed, verified against one another, and embedded within decades of accumulated usage protocols.
The PRENOLIN international benchmark exercise, in which 21 teams applied 23 distinct one-dimensional time-domain nonlinear (NL) site response codes to a common set of problems, illustrates the scale of that investment \citep{Regnier2016}.
The fourth factor is codified implementation guidance.
\citet{Kwok2007} provided guidance on input-motion specification, boundary conditions, and the calibration of Rayleigh damping.
\citet{Stewart2008} benchmarked the principal nonlinear codes and formalized usage protocols, the specification of viscous damping, and the selection of input parameters.
Subsequent practice-oriented guidance extended these conventions into routine application \citep{Stewart2014}.
This proliferation of methods has occurred almost entirely within the boundary of the wave-propagation idealization.
The linear, EQL, frequency-dependent EQL, NL total-stress, and NL effective-stress variants differ in constitutive sophistication while sharing, almost without exception, the assumptions of the SH1D idealization.

\subsection{Three generalizations needed to move beyond the SH1D idealization}\label{sec:sh1d:generalizations}

\begin{figure}[htbp]
  \centering
  \includegraphics[width=\textwidth]{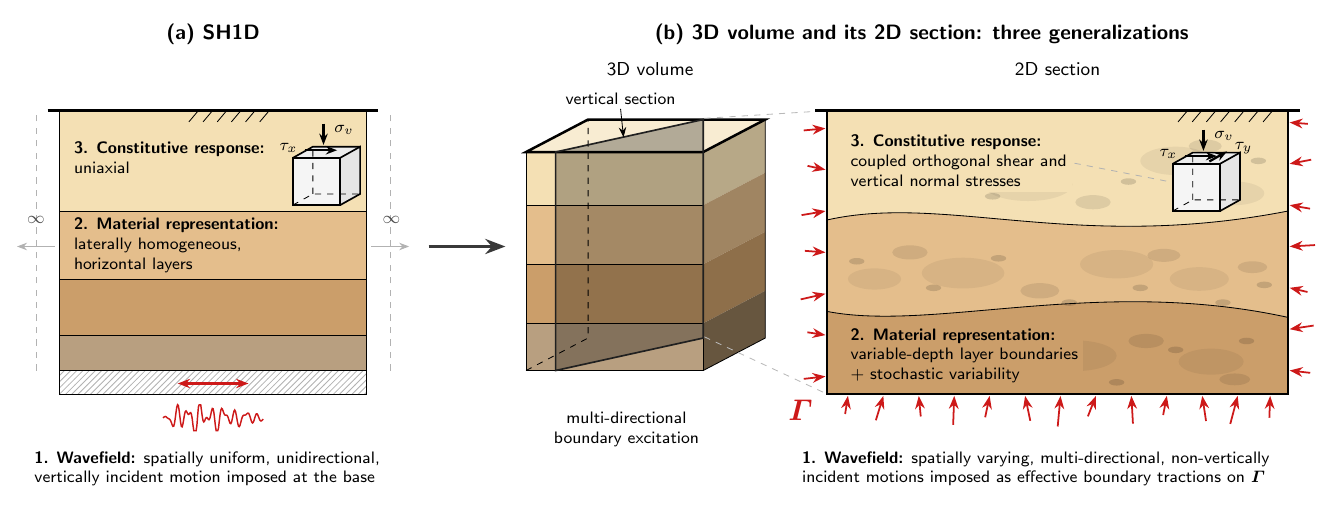}
  \caption{The SH1D approximation and its generalization to three-dimensional site response analysis.
  (a) The SH1D idealization: a laterally infinite, horizontally layered medium subject to single-component base excitation, with its counterparts of the three generalizations numbered as in panel (b).
  (b) The corresponding three-dimensional volume subject to multi-directional boundary excitation, and the two-dimensional section through it (semi-transparent plane) on which the three generalizations of Section~\ref{sec:sh1d:generalizations} are enumerated: (1) the wavefield --- spatially varying, multi-directional, non-vertically incident input motions, imposed on the lateral boundaries and the base as effective tractions on the boundary $\Gamma$ of the local domain via the domain reduction method \citep{Bielak2003}; (2) the material representation --- variable-depth layer boundaries with stochastic variability below site-investigation resolution; and (3) the constitutive response --- multi-axial, illustrated by a soil element subjected simultaneously to shear stresses and normal stresses.}
  \label{fig:generalization}
\end{figure}

It follows from the assumptions of the idealization that SH1D analysis is separated from a general treatment of the physics by three generalizations, each concerning a distinct constituent of the problem, namely the input wavefield, the medium through which that wavefield propagates, and the constitutive response of the medium.
Figure~\ref{fig:generalization} depicts the three, and it is this triad that organizes the remainder of this paper.
The laterally infinite layered medium of SH1D analysis (panel a) generalizes to a three-dimensional volume subject to multi-directional excitation (panel b), and a vertical section through that volume, shown alongside it, permits the three generalizations to be visualized directly, numbered identically in both panels.

The first generalization concerns the \emph{input wavefield}, and comprises two aspects that SH1D excludes together, namely that the general wavefield arriving at a site is not vertically incident, and that it is neither unidirectional nor spatially uniform.
Inclined body waves, laterally propagating surface waves, basin-generated phases, and body-to-surface-wave conversions all violate the assumption of vertical incidence.
Regional-scale comparisons of three-dimensional and one-dimensional responses attribute an appreciable portion of the discrepancy to such arrivals, alongside the basin effects with which they are intertwined \citep[e.g.,][]{Zhang2024}.
Additionally, the true incident wavefield is multi-component and varies across the footprint of any analysis domain, whereas SH1D permits only a single unidirectional horizontal time series.
SH1D, hence, cannot represent, for example, the refraction that diminishes the vertical component of inclined vertically polarized shear (SV) waves as they approach the surface \citep[e.g.,][]{Huang2024}.
The two aspects are treated as one generalization because they are inseparable in practice. An incident wavefield that is spatially variable is thereby non-vertically incident, and both aspects therefore either exist or are absent via the same specification at the boundary of the model.

The second generalization concerns the \emph{material representation}, and specifically the assumption of laterally homogeneous horizontal layering.
Real deposits possess layer boundaries of variable depth and stochastic variability below the spatial resolution of site investigation, and lateral heterogeneity of either kind scatters the incident wavefield.
When a 1D analysis represents the resulting loss of coherent vertically propagating energy by inflating the material damping of the column, the inflation is an apparent damping that reflects energy redistribution rather than material dissipation \citep{TaoRathje2019, delaTorre2022}.
This material representation generalization is doubly consequential, because it both generates non-vertically propagating energy of the kind that the first generalization concerns, and contaminates the inference of the material damping employed within the idealization.
It is also the assumption that the multi-dimensional relaxations of Section~\ref{sec:relaxations} most directly target.

The third generalization concerns the \emph{constitutive response}, which in a general treatment is multi-axial.
Soil elements at depth experience multi-directional shearing along stress paths that are not contained within a single vertical plane, and constitutive models that represent the resulting coupling and stress-path dependence have long been available \citep[e.g.,][]{Elgamal2003, BoulangerZiotopoulou2013}.
These effects are present well before pore-pressure generation becomes material, which at liquefiable sites has been inferred to initiate at average shear strains in the vicinity of 0.04\% \citep{ZeghalElgamal1994}.
Consistent with the small-to-moderate-strain scope adopted here, this third generalization is noted and then deliberately parked; its consequences, and the strain levels at which they become dominant, are revisited in Section~\ref{sec:newparadigm:largestrain}.

Whether the phenomena omitted in the SH1D idealization are consequential in practice is an empirical question, addressed in Section~\ref{sec:evidence} through downhole-array validation evidence and revisited in Sections~\ref{sec:arrays} and~\ref{sec:newparadigm} with respect to the input motions such validations employ and the regional-scale simulations that dispense with the idealization entirely.

\section{Evidence from two decades of downhole-array validation}\label{sec:evidence}
This section establishes that SH1D analyses are biased in systematic ways that, at small-to-moderate strain, persist across constitutive formulations, and that the fraction of sites they model adequately depends strongly on how adequacy is assessed.
Table~\ref{tab:evidence} summarizes the principal quantitative findings reviewed.
\subsection{The observational basis and the discipline of aggregate validation}\label{sec:evidence:basis}

Two decades of vertical seismometer array recording provide the empirical basis upon which essentially all quantitative statements regarding SH1D predictive performance are based.
Subsurface seismic recording has a dual origin.
Borehole seismometry entered practice through observational seismology, most prominently via the deep observation wells constructed around Tokyo from the 1970s, in which instruments were placed kilometers below a noisy megacity in order to detect microearthquakes unobservable at the surface \citep{TakahashiHamada1975}.
The \emph{paired} surface--downhole configuration deployed expressly to isolate near-surface response, in contrast, arose substantially within the geotechnical and strong-motion communities.
The Wildlife liquefaction array was instrumented with co-located accelerometers and pore-pressure transducers to capture liquefaction in situ \citep{YoudHolzer1994}, and the Lotung large-scale seismic test was constructed by the electric power industry to validate soil--structure interaction methodology for nuclear facilities \citep{Tang1990}.
The two lineages subsequently merged at national scale in KiK-net, a seismological network in Japan whose borehole sensors were installed principally for observation quality, and yet whose surface--borehole pairs provided the geotechnical inference opportunity that the ensuing validation literature exploited \citep{Okada2004}.

\begin{table}[htbp]
  \centering
  \caption{ Principal quantitative findings of the downhole-array validation studies reviewed in Section~\ref{sec:evidence}.}
  \label{tab:evidence}
  \footnotesize
  \begin{tabular}{>{\raggedright\arraybackslash}p{3.1cm}>{\raggedright\arraybackslash}p{3.3cm}>{\raggedright\arraybackslash}p{9.0cm}}
  \hline
  Study & Data & Principal finding \\
  \hline
  \multicolumn{3}{l}{\rule{0pt}{2.6ex}\textbf{Suitability of sites for one-dimensional analysis (Section~\ref{sec:evidence:basis})}} \\
  \hline
  \citet{Thompson2012} & 100 KiK-net arrays, weak motion & 69 sites with low inter-event variability; 16 consistent with a one-dimensional medium under a within-motion criterion \\
  \citet{TaoRathje2020tax} & 34 arrays, 28 of them KiK-net & 69\% suitable under the outcrop-resonance taxonomy; 17\% under the criteria of \citet{Thompson2012} for the same 35 analyses \\
  \citet{Hallal2022}; \citet{CoxDawadi2026ncee} & Reading across borehole-array studies & About half of sites poorly modeled in 1D even at small strain; 30--80\% across individual studies \\
  \citet{Pretell2023} & 534 downhole sites & About 7\% one-dimensional in character on the evidence of the observed transfer functions \\
  \hline
  \multicolumn{3}{l}{\rule{0pt}{2.6ex}\textbf{Bias and damping at small-to-moderate strain (Section~\ref{sec:evidence:smallstrain})}} \\
  \hline
  \citet{KaklamanosBradley2018} & 114 KiK-net arrays, 5626 motions & Linear, EQL, and NL analyses all underpredict high-frequency motion; velocity gradients matter more than the constitutive model \\
  \citet{Kaklamanos2020} & 10 KiK-net sites, 398 motions & Refining coarse profiles and halving the small-strain damping reduce the high-frequency bias, and profile randomization often worsens it; halving the damping increases the over-prediction at the fundamental mode and higher modes \\
  \citet{TaoRathje2019} & 4 arrays & Multipliers of 1.5--5.5 on laboratory $D_{min}$, dependent on the response measure matched \\
  \citet{AfshariStewart2019}; \citet{StewartAfshari2021} & California vertical arrays & Laboratory damping under-attenuates; $\kappa_0$-informed damping fits transfer functions slightly better; $V_s$-based damping underpredicts short periods \\
  \citet{ZalachorisRathje2015} & 11 arrays, more than 650 motions & With inflated damping, amplification within about 20\% on average at $\gamma_{max} < 0.1\%$ \\
  \hline
  \multicolumn{3}{l}{\rule{0pt}{2.6ex}\textbf{Strain thresholds and code-to-code variability (Section~\ref{sec:evidence:largestrain})}} \\
  \hline
  \citet{Kaklamanos2013} & 100 KiK-net sites, 3720 motions & At $T<0.5$~s, linear analyses biased from $\gamma_{max} \approx 0.01$--$0.1\%$ and EQL from $0.1$--$0.4\%$; no strain trend at $T>0.5$~s \\
  \citet{ZalachorisRathje2015} & 11 arrays, more than 650 motions & At $\gamma_{max} > 0.1\%$ and $T<0.4$~s, EQL and NL underpredict by up to 70--75\% (55--65\% with strength correction); frequency-dependent EQL overpredicts by up to 75\% \\
  \citet{Regnier2016} & PRENOLIN verification; 21 teams, 23 codes & Code-to-code $\sigma_{\ln}$ from 0.15 at 0.05~g to 0.39 at 0.5~g; about 0.2 with a common treatment of strength and damping \\
  \citet{Regnier2018} & PRENOLIN validation; 2 arrays & Code-to-code $\sigma_{\ln} \approx 0.23$; misfit to observations 0.23--0.58 (Sendai) and 0.18--0.81 (KSRH10), exceeding the code-to-code variability \\
  \hline
  \end{tabular}
\end{table}

Organized comparison of site response predictions with observations predates the array-statistics era.
Community blind-prediction experiments at instrumented test sites, most prominently Ashigara Valley, Japan \citep{Zahradnik1994} and Turkey Flat, California \citep{KwokStewart2008}, solicited predictions from multiple teams in advance of the release of recorded motions, and established the discipline of prediction-before-observation at intensively characterized sites.
The array networks extended that comparison from a small number of test sites to statistically meaningful populations, and it is the resulting aggregate statistics that the remainder of this section reviews.

\begin{figure}[htbp]
  \centering
  \includegraphics[width=\textwidth]{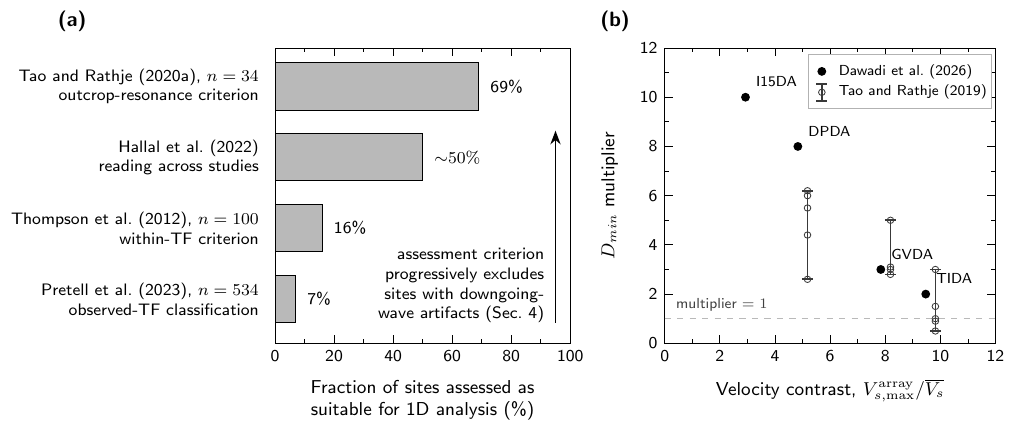}
  \caption{(a) Fraction of downhole array sites assessed as suitable for one-dimensional analysis, by study and assessment criterion.
  The populations differ, so the bars are not a controlled comparison, although 27 of the 28 KiK-net arrays of \citet{TaoRathje2020tax} are among the 100 of \citet{Thompson2012}.
  (b) Small-strain damping multipliers required to reconcile predictions with array observations at the Delaney Park (DPDA), I-15 (I15DA), Garner Valley (GVDA), and Treasure Island (TIDA) downhole arrays, as per-site ranges across response measures from 1D analyses \citep{TaoRathje2019} and as values calibrated on 1D transfer functions and then applied in 2D analyses \citep{Dawadi2026}, plotted against the velocity contrast of the array profile, defined as the $V_s$ of the stiffest layer within the array, $V_{s,\max}^{\mathrm{array}}$, over the time-averaged $V_s$ above it, $\overline{V_s}$.}
  \label{fig:evidence}
\end{figure}

The KiK-net network of Japan, comprising paired surface and borehole accelerometers with published shear-wave velocity profiles, has dominated this literature by virtue of its size and the uniform availability of that characterization \citep{Thompson2009, Thompson2012, Kaklamanos2013, KaklamanosBradley2018, Kaklamanos2020}.
It has been complemented by the international PRENOLIN benchmark exercises at a small number of intensively characterized sites \citep{Regnier2016, Regnier2018}.
Geographical breadth is provided by the California vertical array database \citep{Afshari2019, AfshariStewart2019}, by the surface--downhole network of Taiwan \citep{Kuo2018}, and by validation of simulation-based site response predictions against strong-motion stations in Canterbury and Wellington, New Zealand \citep{delaTorre2020, Kuncar2025b}.
The European contribution is of a different character. It rests on a small number of densely instrumented test sites, chiefly the Mygdonian basin array at EUROSEISTEST \citep{Raptakis1998, Maufroy2015}, and no European network of arrays is comparable in size to those in Japan, California or Taiwan discussed above.
This evidence is collectively interpretable through aggregated residual statistics.
Predictions and observations are compared across large populations of events and sites, with bias and variance decomposed in the manner of ground motion model residual analysis \citep[e.g.,][]{KaklamanosBradley2018}. Figure~\ref{fig:evidence}a summarizes several studies that have examined the suitability of the SH1D assumption via downhole array prediction residuals.

In a taxonomy of 100 KiK-net arrays classified jointly by inter-event variability and by the agreement between empirical transfer functions (ETFs) and theoretical transfer functions (TTFs), \citet{Thompson2012} found that 69 sites exhibited low inter-event variability, and are therefore amenable in principle to a deterministic characterization, yet that only 16 of the 100 possessed responses consistent with those of a one-dimensional medium.
\citet{TaoRathje2020tax} subsequently proposed an operational taxonomy combining ETF--TTF agreement with the consistency of horizontal-to-vertical spectral ratio (HVSR) observations, including that of the fundamental site frequency $f_0$.
That taxonomy has the constructive property of identifying the sites at which one-dimensional analysis is applicable \emph{a priori}, that is, in advance of any strong-motion recording against which the prediction might be tested.
Applied to 34 downhole arrays (35 analyses), the taxonomy assesses 69\% as suitable for 1D analysis within the frequency bands associated with outcrop resonances.
The effect of the criterion is most cleanly seen on a common site population: 27 of the 28 KiK-net arrays analyzed by \citet{TaoRathje2020tax} belong to the 100 of \citet{Thompson2012}, and applying Thompson's criteria to their own 35 analyses classifies 6 (17\%) as one-dimensional against 24 (69\%) under the outcrop-resonance taxonomy, a factor of approximately four at identical sites.
Two qualifications attach to that comparison. The 69\% figure was obtained using three times the laboratory $D_{min}$ and HVSR-adjusted $V_s$ profiles at 10 of the 28 KiK-net sites, so that some profile calibration precedes the assessment, and inter-event variability forms no part of the outcrop-resonance criterion.
As Figure~\ref{fig:evidence}a illustrates and Section~\ref{sec:arrays} examines, the difference reflects the treatment of downgoing-wave artifacts in the assessment criterion, since the two site populations are largely common \citep{TaoRathje2020tax}.

Reading across these and other borehole-array studies, approximately half of sites are poorly modeled by 1D analyses even at small strain (Figure~\ref{fig:evidence}a), with individual studies reporting fractions between approximately 30\% and 80\% \citep{Hallal2022, CoxDawadi2026ncee}.
The most restrictive assessment is that of \citet{Pretell2023}, who classify only about 7\% of a 534-site downhole database as one-dimensional in character on the evidence of the observed transfer functions.
Against generalized-inversion site responses at surface stations, one-dimensional analysis reproduced the shape of the observed response (Pearson correlation above 0.6) at 41\% of 145 KiK-net sites, against 18\% for the borehole-referenced comparisons of \citet{Thompson2012} and \citet{KaklamanosBradley2018}, a difference attributed to over-predicted downgoing-wave effects in borehole-referenced analyses \citep{Zhu2022}.
Consequently, the taxonomies indicate that the domain of applicability of SH1D is narrower than practice generally assumes, and that ambient and weak-motion data increasingly allow that domain to be identified in advance, although a priori identification is not yet reliable \citep{Ornelas2026}.

\subsection{Aggregate performance at small-to-moderate strain}\label{sec:evidence:smallstrain}

Two aggregate findings at small-to-moderate strain emerge from these studies.
At high frequencies, analyses of large KiK-net populations show an underprediction of surface response that is largely insensitive to the constitutive representation employed \citep{Kaklamanos2013, KaklamanosBradley2018}.
At and near the fundamental site frequency, deterministic analyses using laboratory damping over-predict transfer-function amplitude, so that damping above laboratory values is required to reconcile them with the observations \citep[e.g.,][]{Thompson2012, ZalachorisRathje2015, TaoRathje2019}.

Across 5626 ground motions recorded at 114 KiK-net arrays, linear, EQL, and NL total-stress analyses all underpredicted high-frequency ground motion, most severely for the smallest-strain motions \citep{KaklamanosBradley2018}.
The linear analyses, whose damping had been calibrated to weak-motion transfer functions after \citet{Thompson2012}, were the most biased, and the EQL and NL analyses, which used laboratory-based damping curves, less so.
Introducing depth-dependent velocity gradients within coarsely discretized layers influenced this bias more than the choice of constitutive model \citep{KaklamanosBradley2018}, and subsequent hypothesis testing at ten sites well modeled by one-dimensional propagation identified overly coarse velocity profiles as a principal cause, whereas randomization of the velocity profile frequently worsened the underprediction \citep{Kaklamanos2020}.
These findings also sit alongside the earlier attribution analysis of \citet{Thompson2009}, in which the misfit between empirical and theoretical transfer functions at 13 KiK-net sites substantially exceeded the sensitivity of the theoretical functions to independent invasive and non-invasive velocity characterizations, indicating that, at the 13 sites examined, the binding constraint lies in the wave-propagation theory, with the measurement of soil properties of secondary importance.
At one of those sites, the largest peak of the theoretical transfer function approached the 95\% confidence interval of the empirical one only when the intrinsic small-strain damping ratio was increased from 2.5\% to 25\%.

Regarding the second finding, of fundamental-frequency amplification and damping, multipliers of 1.5--5.5 upon laboratory-based small-strain damping were required at four intensively characterized arrays \citep{TaoRathje2019}.
The required multiplier depends strongly upon which response measure the reconciliation targets --- transfer function, response-spectral amplification, peak motions, or Arias intensity --- with matching of Arias intensity recommended as the most suitable criterion.
Figure~\ref{fig:evidence}b shows these per-site ranges together with the multipliers that \citet{Dawadi2026} calibrated on one-dimensional transfer functions at four arrays and then applied in two-dimensional analyses, which vary almost linearly with the velocity contrast of the profile; the significance of that dependence is developed in Section~\ref{sec:relaxations:bridge}.
The two sets are not like-for-like, since the ranges of \citet{TaoRathje2019} are one-dimensional multipliers matched on five response measures, whereas each multiplier of \citet{Dawadi2026} is the smallest that brings the fundamental-mode peak of the one-dimensional theoretical transfer function within one standard deviation of the empirical one, and each set rests on four arrays only.
With such inflated damping, the mean predicted amplification at 11 borehole arrays was within approximately 20\% of that observed, across periods, at peak shear strains below about 0.1\% \citep{ZalachorisRathje2015}.

The aforementioned findings are related, but are attributable to different causes.
At a given site, artificially inflating the small-strain damping to suppress the over-predicted fundamental mode further attenuates the high-frequency response.
\citet{ZalachorisRathje2015} observed this effect at arrays with a strongly over-predicted first mode, where the best-fit damping alleviated the over-amplification only slightly, and at the expense of underpredicting the short-period response.
\citet{Kaklamanos2020} observed the converse when halving the small-strain damping at ten KiK-net sites, and cautioned that the damping should not be reduced artificially, since the high-frequency improvement may be compensating for another source of bias.
The sign of the high-frequency bias when using laboratory-based damping is, however, not common to all datasets.
At five of the 11 arrays of \citet{ZalachorisRathje2015}, increased damping improved the short-period prediction, and at California vertical arrays characterized by high-resolution suspension logging, laboratory-based damping underestimates site attenuation, with $\kappa_0$-informed damping fitting the transfer functions slightly better \citep{AfshariStewart2019}.
Laboratory-based damping represents hysteretic material absorption only, and excludes the effective damping produced by wave-propagation phenomena such as scattering.
The aggregate high-frequency underprediction is therefore a property of the KiK-net populations, for which overly coarse velocity profiles are a principal cause \citep{Kaklamanos2020}, whereas the over-prediction at the fundamental mode is reported across these datasets, and its mechanistic reading is developed in Sections~\ref{sec:arrays} and~\ref{sec:relaxations}.
Differences in response measure, site population, and velocity-profile resolution between studies also contribute \citep{TaoRathje2019, CoxDawadi2026ncee}.

The frequency structure of these deficiencies is also informative.
Misprediction at and near the fundamental site frequency is a major issue in its own right, as the taxonomies of Section~\ref{sec:evidence:basis} and the damping reconciliations above indicate \citep{Thompson2012, TaoRathje2019}.
At higher frequencies, Fourier-domain ground motion modeling indicates that site-to-site variability rises sharply above approximately 3~Hz, and that this variability cannot be recovered from spatially coarse velocity profiles paired with generic damping--velocity relationships \citep{Pilz2025}.
The deeper sedimentary structure can also influence high-frequency surface response through its higher modes, although that influence is modest once the profile extends to a reasonable depth \citep{Kawase2023}.
Hence the frequency bands in which SH1D performance is weakest coincide with those in which site-to-site variability, and therefore the potential reward of site-specific prediction, is greatest.

\subsection{Strain thresholds, method selection, and code-to-code variability}\label{sec:evidence:largestrain}

The evidence at larger strains is organized by thresholds upon the computed maximum shear strain $\gamma_{max}$ (Table~\ref{tab:evidence}).
At periods below approximately 0.5~s, linear analyses become biased from $\gamma_{max} \approx 0.01$--$0.1\%$, and above approximately $0.1\%$ EQL and NL analyses both underpredict amplification, by up to 55--75\% \citep{Kaklamanos2013, ZalachorisRathje2015}.
The EQL underprediction is expected in this strain range, since the strain-compatible properties overdamp the high frequencies, whereas \citet{ZalachorisRathje2015} described the NL underprediction as surprising, and noted the laterally infinite layers of the SH1D idealization as a limitation to be investigated.
The strain level at which EQL and NL predictions diverge can be anticipated before analysis from the shear strain index $I_\gamma = \mathrm{PGV}_{\mathrm{input}}/V_{S30}$ \citep{Kim2016}, although that divergence measures a difference between the two methods, not their accuracy.
Even within the SH1D idealization, code-to-code variability is not negligible, with $\sigma_{\ln}$ rising from 0.15 to 0.39 with input intensity in the PRENOLIN verification \citep{Regnier2016}, and the misfit to observations in its validation phase systematically exceeded the code-to-code variability \citep{Regnier2018}.
Electronic Supplement S1 gives the detail of these studies, including the period dependence of the thresholds and the benchmark statistics.

Taken together, two decades of evidence show that the average response of a class of sites is predictable, that a substantial minority of individual sites are modeled adequately by SH1D analyses and can increasingly be identified in advance, but that the residual biases are systematic, persist across constitutive formulations at small-to-moderate strain, and are pronounced both at the fundamental frequency and, in the KiK-net populations, at the high frequencies where site-to-site variability is greatest.
These findings were obtained by treating the downhole recording as a known input, a \emph{downhole-as-input} paradigm whose assumptions Section~\ref{sec:arrays} scrutinizes.

\section{Challenges in the conventional use of downhole array observations}\label{sec:arrays}
This section argues that the conventional use of downhole arrays can diagnose the limits of SH1D analysis but cannot discriminate among the remedies proposed for them, because the downhole recording it treats as input contains a downgoing wavefield that cannot be separated from the incident one.
\subsection{The downhole-as-input paradigm}\label{sec:arrays:paradigm}

Downhole (vertical) seismometer arrays, comprising one or more subsurface instruments coupled with a ground surface instrument, have become a principal observational basis for the validation of site response analysis methods.
The conceptual appeal of such arrays is easily stated.
The subsurface instrument is considered to record the combined effect of the earthquake source and crustal path, while the surface instrument additionally records the effect of the near-surface soils, such that the difference between the two isolates the site response component of ground motion.
In its conventional application, this conceptualization treats the downhole recording as a known input motion to a one-dimensional wave propagation model.
The recording is applied as a `within' motion in conjunction with a rigid base, following now-standard implementation guidance \citep{Kwok2007, Stewart2008}.
The surface recording is then reserved as the prediction target, and the fidelity of the site response model is judged by the extent to which it is reproduced.

This paradigm has been extraordinarily productive.
The systematic biases summarized in Section~\ref{sec:evidence} --- the aggregate high-frequency underprediction across linear, equivalent-linear, and nonlinear formulations in KiK-net populations; the small-strain `apparent damping' deficit at the fundamental frequency; and the strain thresholds delimiting the validity of specific analysis types --- are all products of the downhole-as-input paradigm.
They constitute essentially the whole of the community's quantitative knowledge of SH1D predictive performance.
The critique developed below is therefore not that the paradigm has failed to be useful, but that its structural assumptions place a limit on the improvement it can support.

\subsection{The inseparability of the incident wavefield}\label{sec:arrays:inseparability}

The central difficulty is that a downhole instrument records the superposition of the upgoing incident wavefield and the downgoing wavefield reflected from the free surface and near-surface impedance structure, and no processing operation can separate the two from a single-sensor recording.
This difficulty is not newly discovered.
\citet{Steidl1996} demonstrated that borehole recordings are contaminated by interference between the up- and downgoing wavefields, and that surface rock sites possess site responses of their own, such that neither constitutes the uncontaminated reference that spectral-ratio practice presumes.
The same conclusion was reached independently at the very site whose analysis had appeared to vindicate the SH1D idealization.
Reinvestigating the Treasure Island--Yerba Buena pair with correlation analysis of vertical-array and surface recordings, \citet{Baise2003} found the rock and soil motions to be poorly coherent and concluded that Yerba Buena Island is an inappropriate reference site for Treasure Island, notwithstanding its two-decade use as one, with the multi-azimuthal 2D analyses of \citet{HallalCox2023} at the same array further illustrating this point.
Consequently, the quantity that the paradigm treats as a known input, the upgoing incident motion, is never actually observed.
It is inferred conditional on precisely the modeling assumptions (one-dimensional response above a half-space) that the validation exercise is intended to test.

The practical manifestations of this circularity are now well documented.
First, the `within' transfer function, both between the surface and downhole recordings and in SH1D predictions, contains destructive-interference troughs associated with the downgoing wavefield, and the corresponding spectral peaks, termed pseudo-resonances by \citet{TaoRathje2020} where they do not coincide with an outcrop resonance, appear as site resonances despite bearing no relation to the amplification experienced at the free surface.
Notably, two profiles with markedly different surface amplification can possess essentially identical within transfer functions, such that agreement between empirical and theoretical within-response provides a false assurance of predictive capability.
\citet{TaoRathje2020} therefore recommend restricting empirical--theoretical comparisons to the frequency bands associated with outcrop resonances.
The recommendation is prudent, but concedes that a substantial portion of the recorded information cannot be interpreted within the paradigm.
Second, at deeper arrays, the within boundary condition induces systematic prediction bias; \citet{ZalachorisRathje2015} attribute the over-prediction of amplification at the first few modal frequencies of arrays deeper than approximately 200~m, which persisted even with increased small-strain damping, to this boundary condition.
Third, the assumption of a homogeneous elastic half-space immediately below the downhole sensor carries a quantifiable error of its own \citep{Cabas2022}.
That assumption is also difficult to reconcile with evidence that the deeper sedimentary column, through its higher modes, can influence high-frequency surface response at some sites \citep{Kawase2023}; the site relevant to surface ground motion therefore extends below the downhole sensor, unless that sensor is installed in seismological bedrock.

\begin{figure}[htbp]
  \centering
  \includegraphics[width=0.8\textwidth]{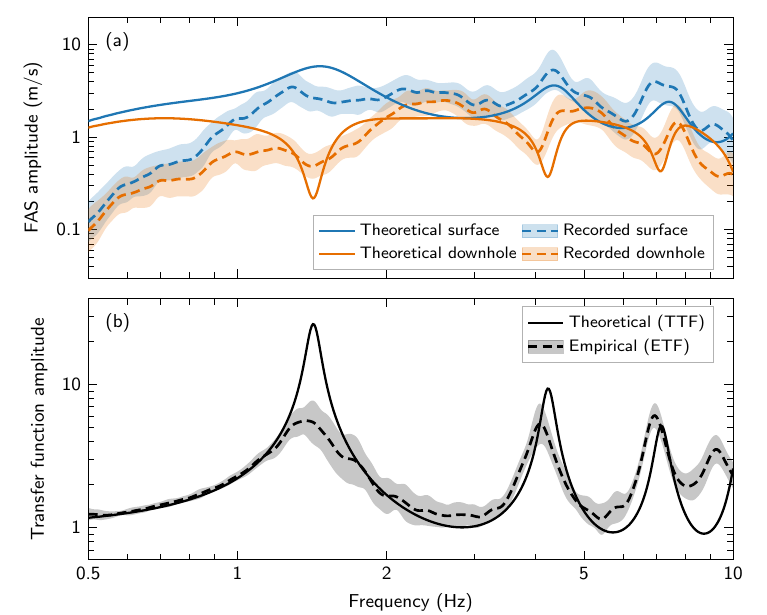}
  \caption{ Downgoing-wave troughs at the Delaney Park downhole array (DPDA), from \citet{DawadiPhD2026}.
  (a) Fourier amplitude spectra (FAS) at the surface and downhole sensors.
  Solid lines are theoretical values from a one-dimensional linear viscoelastic (SH1D) simulation with a Ricker-wavelet input; dashed lines and shading are the median and $\pm\sigma_{\ln}$ range of 38 recorded horizontal components from 19 events, each record scaled by the geometric-mean ratio of the Ricker-input FAS to its downhole FAS over 0.5--10~Hz, with the same factor applied to its surface FAS.
  (b) The theoretical transfer function (TTF) and the median and $\pm\sigma_{\ln}$ range of the empirical transfer function (ETF) of the same records.
  Medians are the exponential of the mean of the logarithms.
  The simulated downhole trough at the fundamental frequency is markedly deeper than the recorded one, and contributes to the over-predicted peak of the TTF.}
  \label{fig:dpda}
\end{figure}

The first of these manifestations is visible directly in recorded spectra.
Downhole spectra exhibit these frequency troughs, but they are less pronounced than SH1D models predict.
For example, Figure~\ref{fig:dpda}a illustrates that at the Delaney Park downhole array (DPDA), the trough at the fundamental frequency in the median recorded downhole spectrum is markedly shallower than that of the corresponding SH1D simulation, and it is the deeper simulated trough that contributes toward the over-predicted peak of the theoretical transfer function (Figure~\ref{fig:dpda}b).
In reality, lateral heterogeneity decorrelates the downgoing wavefield and partially fills the trough, which a laterally homogeneous column driven by a within motion cannot represent.

It is instructive to consider how these symptoms interact with the model-side developments reviewed subsequently in Section~\ref{sec:relaxations}.
Every candidate relaxation of the SH1D idealization --- inclined incident waves, laterally heterogeneous velocity structure, non-plane incident wavefields, and three-dimensional geologic structure --- modifies the two quantities that the downhole-as-input paradigm must assume in order to operate, namely the character of the incident wavefield and the dimensionality of the response.
A validation instrument whose operating assumptions coincide with the hypotheses being tested cannot, even in principle, discriminate among those hypotheses.
In the authors' opinion, this is the appropriate sense in which the conventional paradigm should be judged as having reached the limit of what it can discriminate.
It remains fit for the \emph{diagnosis} of SH1D inadequacy, a task it has performed comprehensively over two decades, but it cannot discriminate among the physics-based remedies that the diagnosis motivates.
This limitation extends to the evaluation of multi-dimensional analyses, which have to date been assessed against the same array observations under the same input assumptions.

\section{Relaxing SH1D: multi-dimensional analyses and their unresolved difficulties}\label{sec:relaxations}
This section reviews what multi-dimensional analyses have achieved, and shows that all of them still depend on an assumed simplified incident wavefield and boundary conditions.
\subsection{Four approaches to relaxing SH1D}\label{sec:relaxations:menu}

\begin{sidewaysfigure}[p]
  \centering
  \includegraphics[width=0.98\textheight]{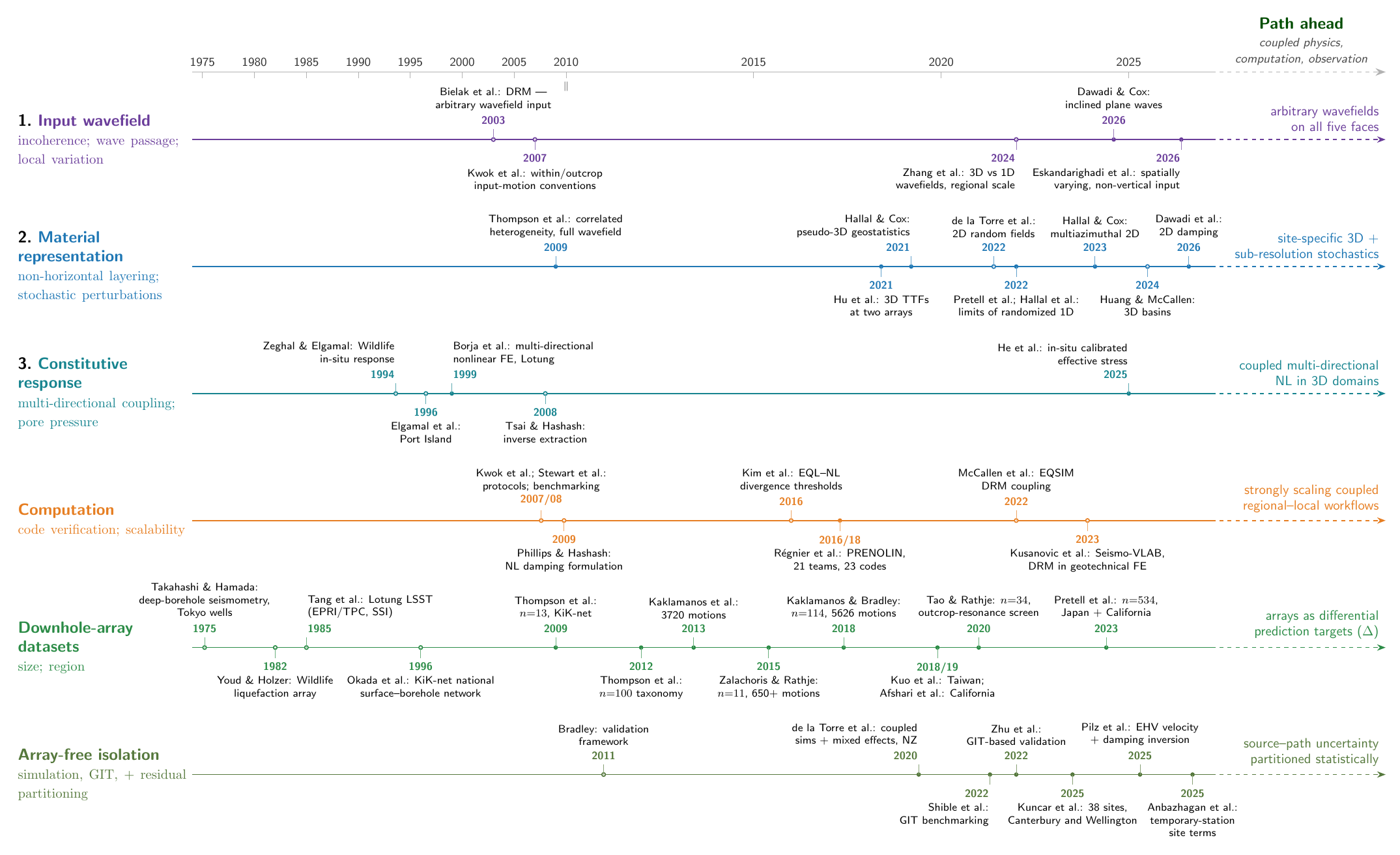}
  \caption{Historical development of research extending beyond the SH1D paradigm, organized by the three generalizations of Section~\ref{sec:sh1d} (rows 1--3), the computational strand, and two observational strands, with the dashed extensions at right indicating the path ahead developed in this paper.
  Filled symbols denote studies containing a direct comparison of predicted and recorded surface site response; open symbols denote enabling capabilities or inference without such comparison.
  The time axis is compressed prior to 2010 (scale-break marker), origin entries are placed at deployment year, and the entries are a representative selection. Electronic Supplement S2 gives the inclusion criterion and the basis for each entry.}
  \label{fig:timeline}
\end{sidewaysfigure}

Given the three generalizations of the SH1D idealization cataloged in Section~\ref{sec:sh1d}, and the systematic prediction deficiencies documented in Section~\ref{sec:evidence}, it is unsurprising that a substantial body of work has sought to relax one or more of the SH1D assumptions while retaining as much of the tractability of the conventional site-response workflow as possible.
The studies reviewed in this section are restricted to those in which site response predictions have been compared against downhole array observations, together with the modeling and computational developments directed toward that purpose; the wider literature on multi-dimensional site response analysis unrelated to downhole arrays is not reviewed.
Figure~\ref{fig:timeline} situates these developments historically, organized by the three generalizations of Section~\ref{sec:sh1d} together with the computational and observational strands upon which they depend.
Progress has been episodic and largely uncoupled across the rows.
The right-hand portion of the figure anticipates the coupled treatment that the remainder of this paper develops, a future in which the three generalizations are addressed together, regional and local computations scale strongly, and observations are used in new ways.
Four broad approaches can be identified, one addressing the input wavefield (row~1 of Figure~\ref{fig:timeline}) and three addressing the material representation (row~2), whereas the constitutive response (row~3) lies outside the present scope (Section~\ref{sec:sh1d:generalizations}).

First, addressing the input wavefield (generalization 1), the assumption of vertical incidence has been relaxed by admitting inclined plane waves into otherwise 1D-layered media, and through numerical formulations such as the Input Lag Method (ILM) and the Inclined Domain Method (IDM), which impose a horizontally propagating phase delay along the base of a laterally extended domain \citep[e.g.,][]{DawadiCox2026incl, Eskandarighadi2026}.
The available evidence indicates that inclinations of $\le 15^{\circ}$ produce only minor changes in the computed transfer-function amplitude in the vicinity of $f_0$, and that larger inclinations shift the fundamental frequency, in both two and three dimensions; inclined incidence therefore does not resolve the amplitude over-prediction that motivates the exercise \citep{DawadiCox2026incl}.
Second, addressing the material representation (generalization 2), stochastic velocity perturbations, generally in the form of spatially correlated random fields superimposed upon a nominally 1D or 2D profile, have been used to introduce scattering into media that are otherwise laterally invariant \citep[e.g.,][]{Assimaki2003, Thompson2009, delaTorre2022}.
Third, also addressing material representation, site-specific pseudo-3D geostatistical models have been constructed, in which the lateral variation of the shear-wave velocity structure is conditioned upon site-specific measurements \citep[e.g.,][]{HallalCox2021}.
Finally, and again addressing material representation, explicitly non-1D geologic structure --- variable depth-to-bedrock, dipping interfaces, and shallow basin geometries --- has been modeled directly \citep[e.g.,][]{Hu2021, Huang2024, delaTorre2026}.

The input-wavefield generalization has the longest observational precedent, although that precedent came from modeling basin structure.
At Treasure Island, it was established well before the multi-dimensional literature matured that the deficiency is one of wavefield composition.
Modeling the vertical-array recordings of a small regional event, \citet{Baise2003} found that no one-dimensional model reproduced the late-arriving energy near 1~Hz present in the observations.
A two-dimensional model of the San Francisco Bay basin, in which surface waves are generated at the basin edges along the Marin Peninsula and trapped within the sediments, produced that arrival, and reproduced the duration and frequency content of the motions better than any one-dimensional counterpart.
The energy that the one-dimensional idealization omitted therefore arrived laterally, from structure outside the analysis column.

The benefits of the three approaches to the material representation are well established.
The introduction of lateral heterogeneity generates scattering, and scattering in turn produces an apparent damping that is physically motivated.
The over-amplification exhibited by deterministic SH1D analyses at heterogeneous sites is thereby at least partially alleviated.
In a study comprising some 5400 realizations of two-dimensional anisotropic correlated random fields, \citet{delaTorre2022} illustrated that median high-frequency intensity measures, including peak ground acceleration (PGA), $SA(T_0)$, and Arias intensity $I_a$, were reduced by the stochastic two-dimensional velocity field by up to 20--40\% relative to the corresponding 1D predictions, and with dispersions of up to approximately $\sigma_{\ln} = 0.5$--$0.8$ for the high-frequency measures.
Notably, this was achieved with material characterization inputs no more demanding than those already required for a 1D analysis.
These reductions are relative to one-dimensional analyses with the same material damping, in a parametric study without comparison to recordings, and the fundamental frequency and its amplification changed by generally less than 10\% \citep{delaTorre2022}.
Against recordings at 21 California vertical arrays, the same approach improved the median transfer-function peaks at several sites but changed the aggregate spectral-acceleration bias negligibly, and at arrays well represented by one-dimensional methods, generic heterogeneity over-represented the scattering and underpredicted amplification at higher-mode frequencies \citep{delaTorre2022b}.
Refraction of the wavefield away from vertical incidence additionally transfers energy into the vertical component, which the SH1D idealization cannot represent at all.

Where the material heterogeneity is instead represented deterministically, from site-specific measurements, the spatial extent over which it matters appears considerably larger than intuition would suggest.
At the Treasure Island array, lateral model extents of at least 600~m were required to capture the scattering-reduced amplification at $f_0$ and at the first higher mode, and extents of 1700~m were required to reproduce the broadening of the fundamental mode and the secondary peak of the empirical transfer function \citep{HallalCox2023}.
This implies an influence area extending approximately 1~km at a site widely regarded as an archetype of 1D behavior, and led those authors to conclude that ``there may not be many truly 1D sites''.
The remainder of this section examines three issues that cut across these approaches.
Section~\ref{sec:relaxations:bridge} connects the explicit-heterogeneity results to the apparent damping of Section~\ref{sec:evidence:smallstrain}, Section~\ref{sec:relaxations:randomization} assesses the randomization of 1D profiles as a surrogate for explicit heterogeneity, and Section~\ref{sec:relaxations:structural} sets out the difficulty that all four approaches share, namely the specification of the incident wavefield.

\subsection{Apparent damping and explicit material heterogeneity: the same physics?}\label{sec:relaxations:bridge}

The ``apparent damping'' literature discussed in Section~\ref{sec:evidence} and the ``explicit heterogeneity'' literature summarized above are hypothesized here to describe the same physics viewed from opposite sides.
The apparent-damping approach absorbs the energy loss caused by unmodeled scattering into an inflated material property, while explicit modeling generates that same loss geometrically by representing the scatterers, at the frequency band of focus.
Recent work bears directly on this connection \citep{Dawadi2026}.
At four downhole arrays (DPDA, I15DA, TIDA, and GVDA), the $D_{min}$ multiplier required for the one-dimensional theoretical transfer function to match the empirical amplitude at the fundamental mode decreased from 8--10 at the two arrays of lowest velocity contrast, DPDA and I15DA, to 2--3 at the two of highest contrast, TIDA and GVDA (Figure~\ref{fig:evidence}b).
Those multipliers were then applied in two-dimensional analyses with pseudo-3D $V_s$ models, which resolve part of the velocity structure responsible for scattering.
In those analyses, the inflated damping improved the predictions only minimally at TIDA and GVDA, which those authors attribute to the dipping layers and strong impedance contrasts that the pseudo-3D models capture there, whereas at DPDA and I15DA the 1D-calibrated multipliers still improved the fit substantially, suggesting scattering sources absent from the models.
\citet{TaoRathje2019} had already hypothesized that the magnitude of the multiplier is related to the depositional environment of the site, larger multipliers being associated with more spatially variable geologic conditions and hence with more wave scattering, and \citet{Dawadi2026} suggest that the large multipliers at their low-contrast arrays stem from scattering sources absent from their models, consistent with that hypothesis.
The corollary drawn here is that the multiplier should approach unity as the model comes to explicitly resolve the scatterers, so that its departure from unity is a measure of model incompleteness rather than of soil behavior, and that the multipliers of 1.5--5.5 reported by \citet{TaoRathje2019} are properly read in those terms.
\citet{Dawadi2026} found, however, that the fundamental-mode amplitudes of their one- and two-dimensional transfer functions differed only slightly, the scattering resolved in two dimensions appearing mainly away from $f_0$.
The corollary was therefore not met for the heterogeneity that their models resolve, although at TIDA two-dimensional models of sufficient lateral extent did reduce the fundamental-mode amplitude \citep{HallalCox2023}, so that the evidence is presently mixed and the second interpretation below carries comparable weight.

A second interpretation of the same correlation is also notable.
A strong velocity contrast within the array places the downhole sensor in stiffer material, where a within motion applied at a rigid base is a closer approximation of reality \citep{TaoRathje2020}, so a smaller multiplier may instead indicate a smaller violation of the assumed downgoing wavefield (Figure~\ref{fig:dpda}).
Both interpretations relate to the downgoing wavefield at the downhole sensor, and they cannot be separated while that wavefield is assumed; they can only be separated once it is predicted, as subsequently proposed (Section~\ref{sec:newparadigm}).

\citet{Dawadi2026} also compared damping formulations in their two-dimensional analyses, and found that the frequency-dependent Rayleigh Mass formulation matched the empirical transfer functions most closely at three of the four arrays, its reduced damping at high frequency being relative to the inflated $D_{min}$ required at the fundamental mode, not to laboratory values (Electronic Supplement S3).
Rayleigh Mass damping therefore compensates for that inflation rather than identifying the physical mechanism of attenuation, and it does not imply that material damping decreases with frequency, which laboratory measurements do not support.

\subsection{Randomization of 1D profiles is not a substitute for modeling heterogeneity}\label{sec:relaxations:randomization}

Randomization of 1D velocity profiles was introduced to represent epistemic uncertainty in the measured profile \citep[e.g.,][]{Rathje2010}, but because it is established practice it has since been used as an inexpensive surrogate for the explicit modeling of lateral heterogeneity \citep[e.g.,][]{Stewart2014, Pretell2022}.
The substitution does not hold for three independent reasons.
First, randomized 1D analyses replicate 2D medians only below approximately 10~Hz, and fail to reproduce either the medians or the variability at higher frequencies \citep{delaTorre2022}.
This is consistent with the observation that profile randomization frequently worsens high-frequency bias \citep{Kaklamanos2020, Hallal2022}.
Second, randomization biases the median downward at $f_0$ relative to the corresponding 2D result, with heavier randomization suppressing the 1D median further while barely affecting the 2D median.
A proposed practice-oriented workaround of adopting $\sigma_{\ln V_s} = 0.25$ together with the 84th-percentile amplification in order to approximate the 2D median at $f_0$ \citep{Pretell2022} implicitly concedes that the randomized-1D median is not a physical quantity.
Finally, the correlation parameters that govern randomization are, in general, unconstrained guesses, whereas spatial variability is a site-specific and measurable property; unconstrained randomization also generates profiles inconsistent with measured surface-wave dispersion \citep[e.g.,][]{Griffiths2016, TeagueCox2016, Passeri2020}.
Site-specific conditioning of the velocity field on inexpensive spatial measurements, such as the roughly two days of H/V acquisition from which a pseudo-3D $V_s$ model was constructed at Treasure Island \citep{HallalCox2021}, which may be viewed as randomization constrained by measurement, is the alternative.
The relative merits of the two approaches have been assessed directly at two borehole arrays, where median transfer functions from one-dimensional profiles extracted from pseudo-3D $V_s$ models matched the empirical transfer functions considerably better than those from randomized profiles \citep{Hallal2022}.
Three-dimensional simulations conducted by \citet{Hu2021} at two further arrays corroborate this finding, with bedrock geometry inferred from surface topography exerting a first-order influence on the transfer function, whereas superimposed von K\'arm\'an perturbations of 5--10\% standard deviation were secondary below approximately 9~Hz.

\subsection{The wavefield specification problem}\label{sec:relaxations:structural}
Every multi-dimensional analysis reviewed above requires an incident wavefield at the boundary of a truncated model, and the manner in which that wavefield is specified is the principal unresolved difficulty.
Two structural problems follow, one concerning the boundary conditions and one concerning the specification of the incident wavefield, and neither is resolved by any of the analyses discussed above.
Set against the achievements of the preceding three subsections, success has been decidedly site-dependent.
For example, the same 2D and 3D downhole array modeling that materially improved predictions at TIDA yielded no discernible improvement at DPDA and I15DA \citep{CoxDawadi2026ncee}.
The reason may be that the structure generating the scattering at those sites is absent from even the pseudo-3D models available, or that the within boundary condition is more strongly violated there (Section~\ref{sec:relaxations:bridge}), so that changing the analysis dimensionality alone changes nothing of consequence.
A qualification to that inconsistency has since emerged at the same arrays.
Three-dimensional analyses at TIDA and DPDA, using pseudo-3D velocity models and validated against 16 and 28 weak-motion recordings respectively, attain their best agreement with observation only when wave passage is admitted at the input, the improvement arising specifically as a reduction of the over-prediction at the fundamental mode and leaving the higher modes largely unaffected \citep{Centella2026}.
The residual deficiency at these sites is therefore not attributable to dimensionality alone, and the character of the incident wavefield is implicated directly.

The first structural problem concerns boundary conditions.
There is no generally accepted means of applying recorded downhole motions to the lateral and basal boundaries of a 2D or 3D model, and the common expedient of attaching free-field 1D columns at the lateral boundaries forces large lateral extents in order to insulate the region of interest from the boundary assumption \citep[e.g.,][]{delaTorre2022, HallalCox2023}, while internal heterogeneity interacts with the free-field 1D columns in ways that are difficult to disentangle from the site response itself.
The second, and more fundamental, concerns wavefield specification.
There exists no consistent means of imposing an arbitrarily complex, non-plane-wave incident wavefield at a truncated boundary, and the downhole-derived plane-wave restriction that pervades the entire literature is a modeling convenience rather than an observational fact.
Recent two-dimensional modeling at Treasure Island that includes both non-vertical incidence and spatially variable input motions arising from path scattering illustrates the difficulty directly \citep{Eskandarighadi2026}.
Such treatment captures part of the observed variability of the empirical transfer function near the fundamental frequency, yet yields only marginal improvement in the mean prediction, consistent with the view that elaborating the incident wavefield without anchoring it to a physical source and path model treats the symptom, but not the root cause.
Analyses that avoid recorded input altogether, by applying an idealized wavelet at a compliant base below the downhole sensor and comparing transfer functions, still impose a plane incident wavefield \citep[e.g.,][]{Dawadi2026}.
Every multi-dimensional analysis cataloged in Section~\ref{sec:relaxations:menu} therefore continues to assume a knowable and simple incident wavefield, which is exactly the quantity that Section~\ref{sec:arrays} argued cannot be observed at a downhole array.
This is the central limitation of the multi-dimensional literature to date, and it lies in the input, so that it would persist with any code or constitutive model.

A rigorous resolution of the wavefield specification problem does, however, exist in the DRM \citep{Bielak2003}.
A complex incident wavefield computed within a background regional model is imposed upon a boundary layer of the local mesh as a set of equivalent effective nodal forces, which removes the requirement that the incident wavefield be representable as a plane wave, or indeed be describable in closed form at all.
The DRM is no longer a theoretical construct. It is now implemented within regional ground-motion simulation frameworks in which the background wavefield is supplied by a physics-based rupture and wave-propagation simulation \citep[e.g.,][]{McCallen2022}.
It is this coincidence that motivates what follows.
The capability required to resolve the wavefield specification problem --- a source-to-site simulation supplying the incident wavefield, coupled to a local nonlinear model through the DRM --- is the same capability required to resolve the validation problem identified in Section~\ref{sec:arrays}, since a simulation that encapsulates the source does not require the incident wavefield to be inferred from the array recordings it is intended to predict.
The paradigm that this suggests is developed in Section~\ref{sec:newparadigm}, together with the maturity of the regional simulation capability upon which it depends.

\section{A new paradigm: downhole arrays as differential prediction targets}\label{sec:newparadigm}
This section proposes a validation paradigm in which the downhole array becomes a differential prediction target, sets out its observables and criteria, and examines the simulation capability on which it depends.
\subsection{Motivation and conceptualization}\label{sec:newparadigm:concept}

\begin{figure}[htbp]
  \centering
  \includegraphics[width=\textwidth]{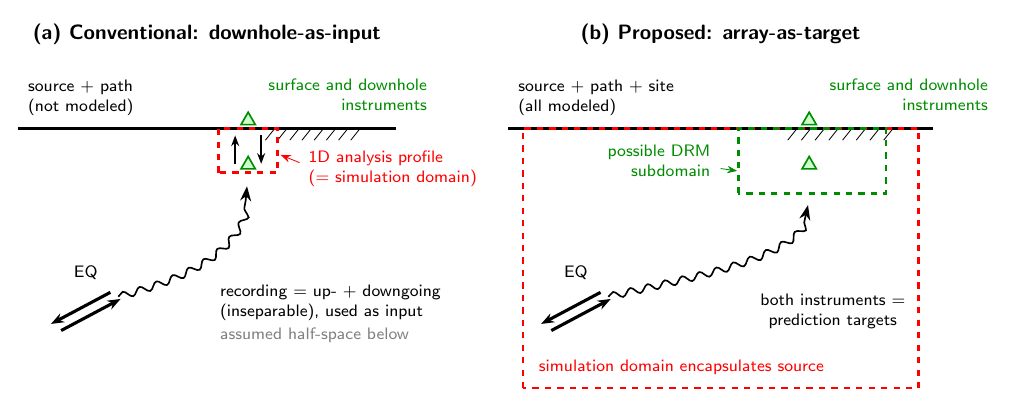}
  \caption{Conventional (left) and proposed (right) conceptualizations of downhole array use in site response validation.
  In the conventional paradigm the simulation domain is the 1D column between the sensors; the downhole recording, an inseparable superposition of up- and downgoing waves, is treated as a known input, with a homogeneous half-space assumed beneath the sensor.
  In the proposed paradigm the simulation domain encapsulates the earthquake source, both instruments are prediction targets, and the downgoing wavefield is predicted.}
  \label{fig:paradigm}
\end{figure}

The difficulties documented in Sections~\ref{sec:arrays} and~\ref{sec:relaxations} share a single root, namely the decomposition of the observed wavefield into a known input and a site response model.
Section~\ref{sec:arrays} demonstrated that the input is not observable at a downhole sensor.
Section~\ref{sec:relaxations} demonstrated that the site response model is not one-dimensional, and that its multi-dimensional generalizations cannot be supplied with a consistent incident wavefield at a truncated model boundary.
It is therefore argued that both difficulties dissolve simultaneously under a single reconceptualization, illustrated schematically in Figure~\ref{fig:paradigm}. The earthquake source is encapsulated within the simulation domain, and the ground motions at \emph{both} the downhole and surface instruments are predicted, incorporating source, path, and site effects in a single forward model chain, and their difference is compared with that observed.
In practical terms, this chain comprises a regional-scale three-dimensional simulation, coupled, most rigorously via the domain reduction method \citep{Bielak2003}, to a local model employing computational and constitutive formulations appropriate to geotechnical response \citep[e.g.,][]{delaTorre2022, McCallen2022}.
Regional-scale simulation and geotechnical site response analysis, long developed as separate disciplines, are converging on such a single model chain, and Electronic Supplement S5 summarizes the maturity of the capability on which the paradigm depends.
Under this paradigm the downhole array is repurposed from an input- and output-providing device to a \emph{differential prediction target}. No recorded motion is used as input, and the recordings at both sensors are reserved for comparison against prediction.
The transfer function between the two sensors is therefore also a prediction target, and it is informative even where the predicted motions at both sensors are biased.

In contrast to the conventional paradigm, the downgoing wavefield, which Section~\ref{sec:arrays} identified as an inseparable contaminant of the presumed input, is in this conceptualization simply part of the predicted total wavefield at the downhole location; it is a prediction to be tested rather than a nuisance to be assumed away.
The within/outcrop dichotomy, the fictitious half-space beneath the sensor, and the restriction to unidirectional single-component input each cease to exist as modeling decisions, because the quantities they approximate are computed explicitly.
Similarly, the one-dimensionality of the site response becomes one hypothesis among several, testable on equal footing by exchanging the local model while holding the incident wavefield fixed.

\subsection{Validation observables and tiered criteria}\label{sec:newparadigm:observables}

Because the source and path are now modeled in the proposed conceptualization (Figure~\ref{fig:paradigm}b), their prediction errors contribute to the residuals at both instruments.
The validation logic must therefore be constructed to prevent these errors from obscuring the site response signal.
For earthquake event $e$ and instrument location $l \in \{S, D\}$, denoting the surface and downhole sensors respectively, the prediction residual is defined as
\begin{equation}
\epsilon_{l,e}(f) = \ln \mathrm{IM}_{l,e}^{\mathrm{obs}}(f) - \ln \mathrm{IM}_{l,e}^{\mathrm{sim}}(f),
\label{eq:residual}
\end{equation}
in which $\mathrm{IM}_{l,e}(f)$ is an intensity measure of the recorded or simulated motion, as a function of frequency $f$.
The most direct choice is the smoothed Fourier amplitude spectrum, for which site effects act multiplicatively and locally in frequency, but the formulation applies to any intensity measure in general.
The primary validation observable proposed here is the differential residual between the surface and downhole instruments,
\begin{equation}
\Delta_e(f) = \epsilon_{S,e}(f) - \epsilon_{D,e}(f)
= \ln\!\left[\frac{\mathrm{IM}_{S,e}^{\mathrm{obs}}(f)}{\mathrm{IM}_{D,e}^{\mathrm{obs}}(f)}\right]
- \ln\!\left[\frac{\mathrm{IM}_{S,e}^{\mathrm{sim}}(f)}{\mathrm{IM}_{D,e}^{\mathrm{sim}}(f)}\right],
\label{eq:delta}
\end{equation}
whose second equality makes explicit that $\Delta_e$ is the misfit between the observed surface-to-downhole spectral ratio and its simulated counterpart.

Two consequences follow directly from Equation~\ref{eq:delta}.
The first is the cancellation of errors common to both sensors.
Decomposing each residual as $\epsilon_{l,e}(f) = c_e(f) + s_{l,e}(f)$, in which $c_e$ collects the source and path errors shared by the two locations and $s_{l,e}$ the location-specific errors, the shared term cancels identically in $\Delta_e = s_{S,e} - s_{D,e}$.
Because vertical sensor separations of order $10^2$--$10^3$~m are small against path lengths of order $10^4$--$10^5$~m, source and path errors are very nearly shared, and the cancellation is very nearly complete.
The second consequence is that the simulated ratio in Equation~\ref{eq:delta} contains the simulated downgoing wavefield exactly as the observed ratio contains the physical one.
The destructive-interference troughs and pseudo-resonances that contaminate the interpretation of observed surface-to-downhole ratios under an assumed upgoing input \citep{TaoRathje2020} therefore appear in both ratios and are compared like with like, without any deconvolution, wavefield separation, or within/outcrop convention.
Whether the simulation reproduces the depth of the observed troughs is also part of the test, since that depth is controlled by the heterogeneity that decorrelates the downgoing wavefield (Figure~\ref{fig:dpda}).

This is the construction adopted by \citet{Hu2021}, who computed theoretical transfer functions at the Garner Valley and TKCH05 arrays from the total wavefield at both sensors in three-dimensional simulations extending 0.4--1~km below the downhole instrument, and attributed the resulting improvement over one-dimensional predictions to the redirection of vertically propagating energy into oblique propagation, which displaces the interference node otherwise located at the downhole sensor.
Their incident wavefield was, however, a record from a neighboring outcrop station, deconvolved through an assumed local profile and imposed as a coherent, vertically incident plane wave over the base of the model; the reference-site problem of Section~\ref{sec:arrays:inseparability} thereby re-enters through the input, and the source remains outside the domain.

$\Delta$ in Equation~\ref{eq:delta} is the prediction-space analog of the empirical surface-to-borehole amplification residual, $\Delta\mathrm{AMP}_{es}$, which \citet{RodriguezMarek2011} decompose into a site-to-site term and a remainder for the KiK-net arrays, and its interpretation benefits from the same mixed-effects statistical methods \citep{KaklamanosBradley2018}.
Errors common to both sensors cancel exactly in a linear system, and therefore nearly so below approximately 0.01\% strain, and approximately so up to 0.1\%.
At larger strains the site response couples nonlinearly to the incident amplitude, so that the errors at the two sensors are no longer simply additive; $\Delta$ retains diagnostic value there, but the formulation is developed here for the small-to-moderate strain regime, and its extension is deferred to Section~\ref{sec:newparadigm:largestrain}.

Aggregation across the $N_e$ events recorded at an array provides the summary statistics through which predictive capability can be judged,
\begin{equation}
\hat{\mu}_{\Delta}(f) = \frac{1}{N_e}\sum_{e=1}^{N_e} \Delta_e(f),
\qquad
\hat{\sigma}_{\Delta}^{2}(f) = \frac{1}{N_e - 1}\sum_{e=1}^{N_e} \left[\Delta_e(f) - \hat{\mu}_{\Delta}(f)\right]^{2},
\label{eq:deltastats}
\end{equation}
in which $\hat{\mu}_{\Delta}(f)$ measures the systematic misprediction of the inter-sensor site response at the array in question, and $\hat{\sigma}_{\Delta}(f)$ its event-to-event variability.
Where results are aggregated across arrays, the array can be indexed by $s$, as $\hat{\mu}_{\Delta,s}(f)$.

\begin{table}[htbp]
  \centering
  \caption{Use of the differential prediction paradigm: observables, statistics, benchmarks, and interpretation.}
  \label{tab:paradigm}
  \footnotesize
  \begin{tabular}{>{\raggedright\arraybackslash}p{2.5cm}>{\raggedright\arraybackslash}p{3.5cm}>{\raggedright\arraybackslash}p{3.4cm}>{\raggedright\arraybackslash}p{5.6cm}}
  \hline
  Tier & Observable & Statistic (over events) & Benchmark and interpretation \\
  \hline
  (i) Incident wavefield & Downhole residual $\epsilon_{D,e}(f)$, Eq.~\ref{eq:residual} & Bias across events; frequency-resolved structure at sub-sensor-column resonances & Bias indistinguishable from zero over the band of interest. Qualifies the source, path, and deep-structure prediction before tier (ii) is read; a check on the full column as well as on the source and path. \\[4pt]
  (ii) Site increment & Differential residual $\Delta_e(f)$, Eq.~\ref{eq:delta} & $\hat{\mu}_{\Delta}(f)$, $\hat{\sigma}_{\Delta}(f)$, Eq.~\ref{eq:deltastats} & $\hat{\mu}_{\Delta} \approx 0$ at stated confidence: site response well predicted at the array. Root-mean-square of $\hat{\mu}_{\Delta,s}$ across arrays compared with the empirical site-to-site amplification variability $\phi_{S2S}^{\mathrm{AMP}}(f)$, and $\hat{\sigma}_{\Delta}$ with the single-station amplification variability $\phi_{\mathrm{AMP}}(f)$ \citep{RodriguezMarek2011}. \\[4pt]
  (iii) Full site response & Surface residual $\epsilon_{S,es}(f)$, Eq.~\ref{eq:partition}, partitioned into a systematic bias $a(f)$, event terms $\delta B_e(f)$, and site terms $\delta S2S_s(f)$ & $a$, $\delta S2S_s$, and the root-mean-square of $a+\delta S2S_s$ across sites & Root-mean-square of $a+\delta S2S_s$ compared with the same quantity for an ergodic empirical model on the same sites and events. Closest to forward use in hazard analysis; no assumption about the depth that controls site response \citep{delaTorre2020, Kuncar2025b}. \\[4pt]
  Application: model comparison & $\Delta_e(f)$ under identical DRM boundary motions, for alternative local models & The tier (ii) statistics, per model & Ranking of laterally homogeneous, stochastically heterogeneous, and geostatistically conditioned models, and of damping formulations; epistemic contributions kept separate. \\[4pt]
  Complementary & Empirical HVSR and $f_0$ consistency; generalized-inversion site terms; array-inferred constitutive behavior & --- & Constrain the full-column model in advance of the differential comparison; not substitutes for it. \\
  \hline
  \end{tabular}
\end{table}

Table~\ref{tab:paradigm} summarizes how these observables should be used.
Two clarifications prevent misinterpretation of the criterion.
First, comparable prediction quality at the two sensors is not, by itself, evidence of predictive capability, since a grossly deficient source--path model paired with compensating site model errors could satisfy such a test trivially.
The criterion is therefore tiered.
In tier (i), the absolute downhole residuals $\epsilon_{D,e}$ must first qualify the incident-wavefield prediction, with negligible bias across events and attention to frequency-resolved structure at the resonances of the sub-sensor column.
In tier (ii), conditional on this qualification, site response capability is assessed through the statistics of Equation~\ref{eq:deltastats}.

The natural benchmarks are the corresponding components of empirical variability, in the established taxonomy of ergodic and single-station variance decomposition \citep{AlAtik2010}, applied to the same partial site response.
The empirical surface-to-borehole amplification residuals of the KiK-net arrays have been partitioned in exactly this way \citep{RodriguezMarek2011}, so the systematic biases $\hat{\mu}_{\Delta,s}(f)$, aggregated across a population of arrays, are compared against the site-to-site amplification variability $\phi_{S2S}^{\mathrm{AMP}}(f)$, and the event-to-event dispersion $\hat{\sigma}_{\Delta}(f)$ against the single-station amplification variability $\phi_{\mathrm{AMP}}(f)$.
Because the two sensors are close together, their within-event residuals are strongly correlated and largely cancel in $\Delta$, which is why the appropriate benchmark is the variability of the amplification.
Comparison with the site-to-site variability $\phi_{S2S}$ of a surface ground motion model is not like-for-like at this tier, because that variability contains the full site response, of which the increment between the sensors is only a part \citep{Zhu2021disc}; it belongs to tier (iii).
Site response at an array is then considered well predicted, over a stated frequency band and strain range, when $\hat{\mu}_{\Delta}(f)$ is statistically indistinguishable from zero at a stated confidence level.
In tier (iii), the surface residuals alone, $\epsilon_{S,es}(f)$ for event $e$ at site $s$, are partitioned as in \citet{delaTorre2020} and \citet{Kuncar2025b},
\begin{equation}
\epsilon_{S,es}(f) = a(f) + \delta B_e(f) + \delta S2S_s(f) + \delta W^{0}_{es}(f),
\label{eq:partition}
\end{equation}
in which $a(f)$ is the systematic bias of the simulation methodology, $\delta B_e(f)$ the between-event term, $\delta S2S_s(f)$ the site-to-site term, and $\delta W^{0}_{es}(f)$ the remaining within-event, within-site residual.
A simulation methodology demonstrably adds site-specific predictive value when the root-mean-square of the total systematic site residual, $a + \delta S2S_s$, across sites falls below the same quantity computed for the ergodic empirical model on the same sites and events.
Applying Equation~\ref{eq:partition} at each sensor also connects the tiers, since the mean differential residual at array $s$ then estimates $\hat{\mu}_{\Delta,s} \approx (a_S - a_D) + (\delta S2S_{S,s} - \delta S2S_{D,s})$, the event terms being largely shared by the two sensors.
That tier is the one most directly comparable with ground motion models and with forward use in hazard analysis, and it requires no assumption about the depth that controls site response.
The same statistics rank competing local models scored under an identical incident wavefield, giving the controlled model comparison of Section~\ref{sec:newparadigm:objections} its quantitative form.

The second clarification is that errors in the structure below the downhole sensor are largely shared by both predictions, and therefore substantially cancel from $\Delta$; the differential observable validates the inter-sensor increment rather than the full site column.
Given evidence that the deeper column can influence high-frequency surface response \citep{Kawase2023}, tier~(i) must be understood as a validation of the sub-sensor structure and not merely a source--path check.
Independent constraints that sense the full column enter the architecture as complementary observables: the consistency of the modeled response with the empirical HVSR, and in particular with the observed $f_0$, which is the least expensive full-column constraint available; generalized-inversion-technique site terms, now benchmarked across implementations \citep{Shible2022} and realized at national scale for the Japanese networks \citep{Nakano2015}; and the in-situ constitutive behavior inferred directly from array records (Section~\ref{sec:newparadigm:largestrain}).

\subsection{Anticipated paradigm consequences and their status}\label{sec:newparadigm:objections}

Three potential limitations of the proposed paradigm are set out below.
Each is judged to be receding with time, and the reason is given in each case.
The first concerns statistical power.
The differential test is limited by the residual noise that the source and path models contribute unequally to the two sensors, and inferences from a single event at a single array will generally be inconclusive.
The natural data for the paradigm are the large populations of small-to-moderate magnitude events recorded at KiK-net-class arrays, namely events that are approximately point-source, well located, and nearly linear in site response.
However, most KiK-net boreholes are 100--200~m deep, and the fundamental frequencies of their sites are commonly several hertz, which is at or above the frequency to which regional simulations are presently reliable at soft sites (see below).
Therefore, the arrays at which the paradigm can be exercised immediately are the deeper, lower-$f_0$ Californian and Japanese installations, of which TIDA, GVDA, La~Cienega, and NMRH04 are representative.
Aggregation across events and arrays recovers power in exactly the manner established by existing large-$N$ array studies.
Constraining the source and path in turn requires each event to be recorded by many stations over a range of distances, which favors dense national networks.
Moreover, the multi-event, multi-azimuth, multi-source-scale design is a diagnostic asset as well as a statistical necessity, because azimuthal or depth dependence of $\Delta$ discriminates incident-wavefield error from local structural error, an attribution the conventional paradigm cannot produce even in principle.

The second concerns frequency and velocity resolution.
Deterministic regional simulations are presently credible to frequencies lower than the band over which SH1D biases are most pronounced, and this is the paradigm's principal current limitation.
The limitation has two parts, the minimum shear-wave velocity that a regional model must resolve and the finer resolution that inelastic response demands, and the domain reduction method addresses both (Electronic Supplement S4).
It confines the low velocities, the fine resolution, and the constitutive complexity to a local subdomain measured in hundreds of meters within a regional domain of tens of kilometers, and it permits the local analyses to be performed after the regional simulation, provided that the DRM boundary motions have been archived.
The residual frequency limit therefore recedes annually, since small local events permit domains of tens of kilometers and maximum frequencies of 5--10~Hz with current resources.
The downgoing-wave ambiguity of the conventional paradigm, in contrast, is not reduced by computational progress.

The third concerns attribution.
When the differential test of Equation~\ref{eq:delta} fails, attribution among the regional velocity model, the local model, and the coupling interface is non-trivial.
The response is that the paradigm converts validation into the controlled model comparison of Table~\ref{tab:paradigm}.
The same archived DRM boundary motions drive each alternative local model (laterally homogeneous, stochastically heterogeneous, or geostatistically conditioned, and with alternative damping formulations), and each is scored against the identical observable.
This achieves the separation of epistemic contributions advocated within a formal validation framework for array-based analyses \citep{Bradley2011}, which requires multiple prediction--observation pairs before inferences of statistical significance are drawn, and which the differential residual and its benchmarks make operational.
Without such separation, an improved fit obtained by inflating $D_{min}$, refining a velocity gradient, or changing codes may reflect compensating errors, and cannot be attributed to better-modeled physics.
The community benchmarking discipline that this requires exists in its two halves but not in their combination. It exists for one-dimensional site response through PRENOLIN \citep{Regnier2016, Regnier2018}, and for regional three-dimensional wave propagation through the Grenoble Valley code comparison \citep{Chaljub2010} and the EUROSEISTEST verification and validation project (E2VP), in which numerical predictions were tested against recordings of the Mygdonian basin array to 4~Hz \citep{Maufroy2015}.
No analogous exercise yet spans the coupled regional-plus-DRM-plus-geotechnical workflow with the boundary condition as a controlled variable, and one is needed before differential residuals can be read as evidence about site physics, independent of implementation choices.

One boundary on what the paradigm delivers should be stated explicitly.
It resolves the input and validation problems; it does not resolve the characterization problem.
At sites of the DPDA and I15DA type, where the structure responsible for scattering is absent from the available velocity model, the local model remains the binding constraint whatever the input, and the contribution of the paradigm there is to render that attribution unambiguous; it does not remove the deficiency.

Finally, the paradigm implies something beyond downhole arrays.
Once validation is framed as differential predictability under a common incident wavefield, the downhole array loses its privileged status as the only instrument configuration of value.
A precedent exists with a surface reference station.
\citet{Kuncar2025b} analyzed target and reference sites in Wellington with the same simulated incident wavefield, modeled both with the same site response method, and compared the simulated relative site response with that observed between the two stations.
Surface arrays, basin transects, and distributed fiber sensing become admissible validation targets under the same logic, with the vertical differential remaining the most attractive because it most directly separates the near-surface increment from source and path.

\subsection{Extension toward large strain}\label{sec:newparadigm:largestrain}

The scope adopted throughout this paper has been restricted to the small-to-moderate strain regime, and this restriction is part of the argument.
Within this regime the dominant sources of prediction error are not constitutive; they are the composition of the incident wavefield, the apparent damping produced by scattering from lateral heterogeneity, and the magnitude and frequency dependence of small-strain damping.
If site-specific predictive capability can be demonstrated in this regime, in which plasticity is limited but every other component of the physics is fully exercised, then extensions to the moderate-to-large strain regime inherit a foundation whose wave-propagation, boundary-condition, and characterization components have already been validated.
Conversely, a nonlinear constitutive model calibrated to reproduce strong-motion array observations while the incident wavefield remains misspecified is calibrated, at least in part, to compensate for errors that have nothing to do with soil behavior, a concern that the differential formulation is intended to guard against.
The challenges that the large-strain regime adds are constitutive, in the multi-directional shearing of the third generalization and the generation, redistribution, and dissipation of excess pore pressure; numerical, in the strain localization and mesh dependence that softening introduces; and observational, in that strong-motion array recordings at strains large enough to discriminate between competing constitutive formulations remain scarce.

At sites of extreme nonlinearity the constitutive problem cannot be deferred.
At Port Island in the 1995 Hyogoken-Nanbu earthquake, effective-stress analysis driven by the motion recorded at 32~m depth reproduced the recorded surface and 16~m accelerograms through liquefaction of the reclaimed fill \citep{Cubrinovski1998}; such analyses inherit the input assumptions of Section~\ref{sec:arrays}, but they show that the constitutive model is decisive once liquefaction occurs.
The in-situ inference tradition \citep[e.g.,][]{ZeghalElgamal1994, Zeghal1995, TsaiHashash2008, Seylabi2020} and the paradigm proposed here are complementary.
The inference tradition supplies constitutive constraint of a kind that no amount of wavefield fidelity can provide, while the proposed paradigm supplies the physically consistent input that array inference has always had to sidestep.

\section{Concluding remarks}\label{sec:conclusions}

This paper has examined the three generalizations that separate the ubiquitous SH1D idealization from a general treatment of the physics of seismic site response --- of the input wavefield, of the material representation, and of the constitutive response --- and has argued that, at small-to-moderate strain, the persistent limitations of site response prediction are located predominantly in the first two rather than in the sophistication of the constitutive models applied within the idealization.
The argument proceeded from the structure of the idealization (Section~\ref{sec:sh1d}) through two decades of downhole-array validation evidence (Section~\ref{sec:evidence}).
That evidence shows that the fraction of instrumented sites assessed as amenable to one-dimensional analysis ranges from approximately 7\% to 69\% across studies, and from 17\% to 69\% between two criteria applied to the same sites, according to their treatment of downgoing-wave artifacts, and that biases at the fundamental frequency, and underprediction at high frequency in the KiK-net populations, persist across linear, equivalent-linear, and nonlinear formulations alike.
The downhole-as-input paradigm which produced that evidence is fit for the diagnosis of these limits but cannot discriminate among the remedies proposed for them, because every remedy modifies the two quantities the paradigm must assume (Section~\ref{sec:arrays}).
Multi-dimensional analyses that relax the SH1D assumptions can reproduce observed apparent damping and scattering, and are consistent with reading the damping multipliers of 1.5--5.5 as a proxy for unmodeled heterogeneity or for violation of the within boundary condition, but they continue to assume a knowable and simple incident wavefield (Section~\ref{sec:relaxations}).
Encapsulating the source within the simulation domain and treating downhole arrays as differential prediction targets dissolves both difficulties at once, and the differential residual, with its tiered criterion and its benchmarks against the empirical variability of surface-to-borehole amplification and of surface ground motion, gives that validation a quantitative form (Section~\ref{sec:newparadigm}).

Returning to the question posed by \citet{Boore2004}, the answer offered here is a sharpened version of ``it depends''.
Prediction of the average response of a class of sites is mature, and its residual dispersion is reasonably well characterized.
Site-specific, earthquake-specific prediction remains limited, and it is argued that the binding constraints are wave-propagation physics and validation methodology, at least at small-to-moderate strain, and constitutive sophistication is a secondary constraint in that regime.
What has changed is that the tools required to relax those constraints --- regional-scale simulation of sufficient bandwidth, rigorous domain-reduction coupling, and in-situ measurement of the parameters that have hitherto been calibrated by inference --- now exist, and are maturing from proof-of-concept demonstration toward routine application.
The same computational move addresses both difficulties, since encapsulating the source removes the misspecified boundary condition from the modeling problem and the contaminated reference from the validation problem.
Demonstrated predictive capability in the small-to-moderate strain regime is, in turn, the prerequisite for assessing the probabilistic predictive capability of large-strain site response, since a constitutive model calibrated against a misspecified wavefield is calibrated in part to errors that have nothing to do with soil behavior.

Four concrete and near-term actions follow.
\begin{enumerate}
\item A community benchmark exercise for two- and three-dimensional ground response analysis with DRM input, evaluated against weak-motion downhole array data, extending the code-to-code discipline established by PRENOLIN \citep{Regnier2016, Regnier2018} and the three-dimensional verification--validation lineage of E2VP \citep{Chaljub2010, Maufroy2015} to coupled workflows in which the boundary condition, and not only the constitutive model, is a controlled variable, and, in the large-strain extension, drawing on the parallel discipline established for effective-stress analyses by the LEAP centrifuge exercises \citep{Manzari2018}.
\item The use of existing taxonomies \citep[e.g.,][]{Thompson2012, TaoRathje2020tax} to state explicitly, in any validation claim, the class of site to which a demonstrated capability applies.
\item In-situ damping measurement campaigns at instrumented sites, exploiting joint inversion of array records \citep{Seylabi2020}, performed within the differential framework so that the inversion does not inherit the input assumptions of Section~\ref{sec:arrays}, in order to displace the inflated $D_{min}$ multipliers presently in use.
\item Open libraries of archived wavefield inputs generated by regional-scale simulation at instrumented array locations, which the archival of DRM boundary motions demonstrated by \citet{McCallen2022} renders practicable, so that site response modelers without access to regional simulation capability may nonetheless participate in the validation program; a community-curated repository is required, and an existing hosting venue such as DesignSafe would give the action an owner.
\end{enumerate}
Thus, it is advocated that the site response community redirect a meaningful share of its effort from constitutive refinement, whose marginal return is presently limited by the quality of the input it is given, toward the wavefield, material characterization, and validation infrastructure upon which any credible extension to the large-strain regime will ultimately depend.

\section*{Acknowledgments}
The authors thank Nishkarsha Dawadi (Utah State University) for the analyses shown in Figure~\ref{fig:dpda}.
This research was partially funded through The Royal Society of New Zealand, NZ Natural Hazards Commission, and QuakeCoRE: The New Zealand Centre for Earthquake Resilience.
This is QuakeCoRE publication number 1298.

\section*{Conflicts of interest}
The authors declare no conflicts of interest.

\section*{Data availability statement}
No new data were generated in this study.
The analyses shown in Figure~\ref{fig:dpda} are reported in \citet{DawadiPhD2026}, and the cited references provide all other data used in this article.

\nocite{Elgamal1996, Borja1999, He2025, Kusanovic2023, Anbazhagan2025}
\bibliographystyle{abbrvnat}
\bibliography{../references}

\end{document}


\maketitle

This Electronic Supplement gives the basis for the entries of Figure~4, and detail supporting Sections~3.3, 5.2, 6.1 and~6.3 of the main paper.
Section, figure, table and equation numbers without the prefix S refer to the main paper.

\section{Strain thresholds, method selection, and code-to-code variability}\label{es:S1}
This section gives the detail summarized in Section~3.3 of the main text.

The evidence at larger strains is organized naturally by tiered thresholds upon the computed maximum shear strain $\gamma_{max}$.
Across 100 KiK-net sites and 3720 motions, \citet{Kaklamanos2013} found that, at spectral periods $T < 0.5$~s, linear analyses become biased for $\gamma_{max} \approx 0.01$--$0.1\%$, that EQL residuals begin to deviate over the range $0.1$--$0.4\%$, and that beyond approximately $0.4\%$ EQL analyses underpredict the surface response unconservatively.
At $T > 0.5$~s, linear and EQL residuals showed no discernible trend with strain.
In contrast, the departure at short periods is substantial.
For strains exceeding approximately $0.1\%$ and periods below approximately $0.4$~s, \citet{ZalachorisRathje2015}, analyzing 11 arrays (nine of them KiK-net) and more than 650 motions, reported that EQL and NL analyses both underpredict amplification by up to 55--75\%, depending on whether strength-corrected modulus reduction curves are adopted, whereas frequency-dependent EQL analyses overpredict it by up to 75\%.
The EQL underprediction is expected in this strain range, since the strain-compatible properties overdamp the high frequencies, whereas \citet{ZalachorisRathje2015} described the NL underprediction as surprising, and noted the laterally infinite layers of the SH1D idealization, with a possible base-isolation effect, as a limitation to be investigated.
The California and Taiwan arrays have to date supported predominantly small-strain analyses \citep{AfshariStewart2019, Kuo2018}, and the principal large-strain analysis of a non-KiK-net vertical array, spanning elastic to strongly nonlinear response at a single Japanese site, is that of \citet{Yee2013}; whether the KiK-net thresholds transfer across regions and depositional environments therefore remains open.

The strain level at which EQL and NL predictions diverge can be anticipated before analysis.
\citet{Kim2016} demonstrated that the shear strain index $I_\gamma = \mathrm{PGV}_{\mathrm{input}}/V_{S30}$ correlates with the divergence between the two sets of methods. The predictions are essentially identical below $I_\gamma \approx 0.03\%$, and divergence commences at progressively lower strains as frequency increases.
Two mechanisms are identifiable, namely over-resonance of the EQL solution near its softened, strain-compatible site frequency, arising from its time-invariant properties, and overdamping of the EQL solution at high frequency.
These are differences between the two methods, not measures of their accuracy, and the comparison with observations above found both underpredicting at short periods and strains above approximately 0.1\%.
Generalizations across period warrant caution.
Model-free statistical analysis of KiK-net surface-to-borehole spectral ratios shows that nonlinearity is not uniformly deamplifying. Below a site-specific frequency $f_{NL}$, the strong-motion response may be \emph{amplified} relative to the linear characterization of the same site, owing to the downward shift of the predominant frequency \citep{Regnier2013, Loviknes2025}.

Finally, even within the SH1D idealization, and even for a single intensively characterized profile, the epistemic variability associated with code implementation is not negligible.
In the verification phase of the PRENOLIN benchmark, involving 21 teams and 23 codes, the code-to-code standard deviation of the computed response rose from $\sigma_{\ln} = 0.15$ at a base PGA of 0.05~g to $\sigma_{\ln} = 0.39$ at 0.5~g, and was reduced by almost 50\%, to approximately $\sigma_{\ln} = 0.2$, where the participating codes adopted a common implementation of shear strength and damping \citep{Regnier2016}.
In the subsequent validation phase, the code-to-code standard deviation of computed surface response spectra was approximately $\sigma_{\ln} = 0.23$, essentially irrespective of site and input motion, with the specification of shear strength identified as the dominant lever upon that spread and the use of multiple codes recommended as routine practice \citep{Regnier2018}.
This line of work extends the earlier benchmarking of nonlinear ground response implementations against exact solutions and the implementation guidance that followed from it \citep{Kwok2007, Stewart2008}.
The validation phase also measured accuracy, with the recorded downhole motions used as input.
Its misfit, the root-mean-square logarithmic distance between the codes' predicted response spectra and the observed spectrum near the fundamental frequency, computed for each input motion, combines the average bias of the predictions with their scatter, and it systematically exceeded the code-to-code variability \citep{Regnier2018}.
In natural-log units (converted from the published $\log_{10}$ values), the misfit lay between approximately 0.23 and 0.58 at the Sendai site and between 0.18 and 0.81 at KSRH10, against a code-to-code range of 0.14 to 0.35, indicating that the predictions were biased on average.
The misfit was generally smallest for the weakest input motions.

\section{Basis for the entries of Figure~4}\label{es:S2}
This section gives the inclusion criterion for Figure~4 of the main paper and the basis for each entry, row by row.

\subsection{Inclusion criterion}
The studies that have analyzed shallow geotechnical systems with non-horizontal layering, stochastic heterogeneity, or advanced constitutive models are very numerous, and a timeline that admitted them all would be neither readable nor informative.
The entries of Figure~4 are therefore restricted by the following criterion.
A study receives a filled symbol if it compares a predicted with a recorded surface site response observable, either the surface ground motion itself or a surface-referenced transfer function, with the prediction obtained either from a downhole recording used as input or from explicit modeling of the source and path coupled with site response.
Within this class, entries are selected because they introduced a new computational, constitutive, or material-representation element into such a comparison, or because they extended the field through a large number of prediction--observation pairs.
A study receives an open symbol if it contributed an enabling capability, namely a formulation, implementation, benchmark, or inferential technique, upon which later recording-comparison studies rest, without itself containing such a comparison.
Capability implementations that have not yet supported recording-comparison studies at geotechnically resolved near-surface scales, such as explicit plasticity within regional codes (Section~\ref{es:S5}), are excluded.
The dashed extensions at the right of the figure state, for each row, the advance on which the paradigm of Section~6 depends.

\subsection{Row 1: input wavefield}
\citet{Bielak2003} derived the domain reduction method, the only formulation by which an arbitrarily complex incident wavefield, non-planar, multi-component, and spatially variable, can be imposed rigorously on the boundary of a truncated near-surface domain.
It contains no comparison with recordings, but every coupled regional--local validation in the figure ultimately rests upon it.
\citet{Kwok2007} codified the within and outcrop input-motion conventions and base conditions of 1D practice against exact solutions, and is therefore the canonical statement of how the conventional paradigm supplies its input.
\citet{Zhang2024} compared surface motions from 2912 one-dimensional analyses with regional three-dimensional simulations for Istanbul, and attributed the systematic differences to basin-generated and non-vertically incident arrivals.
That comparison is between simulations, not against recordings, which is why the entry is open.
\citet{DawadiCox2026incl} applied inclined plane-wave input in 2D and 3D analyses at the Delaney Park array and compared the predictions with empirical transfer functions, finding that inclinations of up to $15^{\circ}$ produce only minor changes, a negative result of direct value in scoping the problem.
\citet{Eskandarighadi2026} admitted both non-vertical incidence and spatially variable input motions in 2D models of Treasure Island and compared the results with empirical transfer functions, capturing part of the observed variability near the fundamental frequency while improving the mean prediction only marginally.

\subsection{Row 2: material representation}
\citet{Thompson2009} showed at 13 KiK-net sites that the misfit between empirical and theoretical transfer functions exceeds the sensitivity of the theory to independent velocity characterizations, the founding demonstration that the representation of the material, not its measurement, is the binding constraint.
\citet{HallalCox2021} introduced the H/V geostatistical construction of pseudo-3D velocity models from a single measured profile and inexpensive spatially distributed measurements, and applied it at downhole arrays in the companion paper.
\citet{Hu2021} computed surface-to-downhole transfer functions from three-dimensional simulations at Garner Valley and TKCH05, including bedrock geometry inferred from surface topography, and found markedly better agreement with the empirical transfer functions than one-dimensional predictions gave.
\citet{delaTorre2022} established, through 5400 realizations of two-dimensional correlated random fields requiring only 1D-level inputs, that scattering redistributes high-frequency energy and produces apparent damping, in a sensitivity study without comparison to recordings.
\citet{Pretell2022} and \citet{Hallal2022} share an entry.
\citet{Pretell2022} showed that randomized-1D medians understate the two-dimensional median response at the fundamental frequency, proposed the 84th-percentile workaround, and supported it with comparisons against empirical data from four downhole arrays.
\citet{Hallal2022} compared median transfer functions from 1D profiles extracted from pseudo-3D models with those from randomized profiles, and with the empirical transfer functions, at two arrays.
\citet{HallalCox2023} quantified, against recorded transfer functions at Treasure Island, the lateral model extent of 600 to 1700~m required before the scattering-controlled features of the empirical response are captured.
\citet{Huang2024} evaluated the applicability of 1D analysis within shallow sedimentary basins against three-dimensional simulations serving as the reference and, like \citet{Zhang2024}, is referenced to simulations, not recordings.
\citet{Dawadi2026} calibrated small-strain damping multipliers on one-dimensional transfer functions at four arrays, found that they correlate with the velocity contrast of the profile, and compared numerical damping formulations in two-dimensional analyses against the empirical transfer functions.

\subsection{Row 3: constitutive response}
\citet{ZeghalElgamal1994} and \citet{Elgamal1996} evaluated shear stress--strain histories and effective-stress response directly from the array recordings at Wildlife and Port Island.
They contain no forward prediction, but they originated the inferential use of arrays upon which the in-situ constitutive constraint of later studies rests.
\citet{Borja1999} propagated a fully nonlinear, multi-directional bounding-surface model through the Lotung profile and compared the computed motions with the array recordings of a 1986 event, among the earliest recording-constrained demonstrations of multi-directional constitutive response in site response analysis.
\citet{TsaiHashash2008} formalized the inverse extraction of dynamic soil behavior from array recordings within an optimization framework, extending the inferential line of Zeghal and Elgamal.
\citet{He2025} reproduced the recorded nonlinear ground response and pore-pressure variations at Wildlife in forward effective-stress analysis using soil properties derived in situ.

\subsection{Row 4: computation}
\citet{Kwok2007} and \citet{Stewart2008} established usage protocols and benchmarked the principal nonlinear 1D codes against exact solutions, the verification discipline that later validation exercises presuppose.
\citet{PhillipsHashash2009} removed the frequency dependence of viscous damping in nonlinear time-domain analysis, a formulation adopted across the codes later applied in validation studies.
\citet{Kim2016} mapped, through large simulation suites, the strain and frequency ranges in which equivalent-linear and nonlinear analyses diverge, providing the method-selection thresholds used in validation studies.
\citet{Regnier2016} and \citet{Regnier2018} quantified code-to-code variability across 21 teams and 23 codes in a verification phase, and carried the same discipline into a validation phase against recordings at instrumented sites, the only entry in this row in which the benchmark ends in a comparison with recordings.
\citet{McCallen2022} implemented DRM coupling between a regional solver and local models within an exascale fault-to-structure framework, supplying the computational architecture that the proposed paradigm requires.
\citet{Kusanovic2023} provides an open-source finite-element implementation that includes the DRM, an example of the local-side software on which coupled validation depends.

\subsection{Row 5: downhole-array datasets}
Four origin entries, placed at deployment year with later published anchors, record the dual lineage of subsurface recording.
\citet{TakahashiHamada1975} describe the deep-borehole seismometry of the Tokyo observation wells, installed for noise reduction and microearthquake detection, not site response.
\citet{YoudHolzer1994} describe the Wildlife liquefaction array (deployed 1982), which paired accelerometers with pore-pressure transducers.
\citet{Tang1990} describe the Lotung large-scale seismic test (deployed 1985), built to validate soil--structure interaction methodology.
\citet{Okada2004} describe KiK-net (deployed from 1996), the national-scale merger of the two lineages, whose surface--borehole pairs underpin most of the filled entries in this row.
\citet{Thompson2009} (13 sites) and \citet{Thompson2012} (100 sites) scaled the comparison to network size and introduced the taxonomy separating sites amenable to 1D representation from those that are not.
\citet{Kaklamanos2013} (3720 motions) established the strain thresholds of linear and equivalent-linear validity, \citet{ZalachorisRathje2015} (11 arrays, more than 650 motions) quantified the large-strain underprediction, and \citet{KaklamanosBradley2018} (114 arrays, 5626 motions) showed that high-frequency underprediction in KiK-net populations persists across constitutive formulations.
\citet{Kuo2018} (Taiwan, 15 surface--downhole stations) and \citet{Afshari2019} (California, 21 usable vertical arrays) extended the observational basis beyond Japan.
\citet{TaoRathje2020tax} (34 arrays) rebuilt the assessment criterion around outcrop resonances, giving the 69\% suitability fraction of Figure~2a, and \citet{Pretell2023} (534 arrays in Japan and California) classified only about 7\% as one-dimensional in character on the evidence of the observed transfer functions.

\subsection{Row 6: array-free isolation}
\citet{Bradley2011} formalized a validation framework that separates the site model, the constitutive model, and the methodology across multiple prediction--observation pairs, within which array-free isolation becomes statistically interpretable.
\citet{delaTorre2020} predicted surface recordings at 20 Canterbury stations across 11 events by coupling hybrid broadband simulations with nonlinear site response, and partitioned the residuals by mixed-effects regression, the closest existing realization of the paradigm of Section~6.
\citet{Shible2022} benchmarked generalized-inversion site terms across implementations, establishing their stability and their dependence on the reference condition.
\citet{Zhu2022} used generalized-inversion site responses at surface stations to assess the success rate of one-dimensional analysis without borehole referencing.
\citet{Kuncar2025b} extended the coupled simulation and residual partitioning of \citet{delaTorre2020} to 38 sites in Canterbury and Wellington, including a comparison of target and reference sites under a common simulated wavefield.
\citet{Pilz2025} inverted earthquake-based horizontal-to-vertical spectral ratios for site-specific velocity and damping structure and compared the resulting response with recordings.
No conclusion of the main paper rests on such inversions.
\citet{Anbazhagan2025} constrained site terms in a Bayesian inversion of weak motions recorded by temporarily deployed stations at two dam sites, and compared the resulting empirical transfer functions with 1D analytical ones, extending the approach beyond permanent arrays.

\subsection{Candidates considered and not shown}
Explicit near-surface plasticity within regional codes \citep{Roten2014, Taborda2012} is excluded because such implementations do not resolve the near-surface at the meter scale of deterministically characterized geotechnical variability, and have not yet supported recording comparisons of near-surface site response at that scale (Section~\ref{es:S5}).
The spatial-incoherence and wave-passage literature of engineering seismology is not represented in the input-wavefield row, and is the most significant known gap.

\section{Damping formulations in multi-dimensional analyses}\label{es:S3}
This section expands on the comparison of damping formulations summarized in Section~5.2 of the main text.

\citet{Dawadi2026} also raise a further methodological question that this paper poses but does not resolve.
Comparing Full Rayleigh, Maxwell, and Rayleigh Mass damping in two-dimensional analyses at the same four arrays, they found that the frequency-dependent Rayleigh Mass formulation gave the closest match to the empirical transfer functions at three of the four sites, reducing transfer-function misfit by 27--44\% relative to Full Rayleigh and by 44--49\% relative to Maxwell, while permitting average time steps more than eight times larger than possible with Full Rayleigh damping.
The frequency-independent Full Rayleigh and Maxwell formulations, applied with inflated $D_{min}$, systematically overdamped the higher modes, while the frequency-dependent Rayleigh Mass formulation did not.
Those authors read this as challenging the long-standing assumption that frequency-independent damping is inherently preferable.
The reduced damping at high frequency is, however, relative to the inflated damping required to match the amplitude of the fundamental mode, not relative to laboratory values.
Once the damping has been heuristically inflated to match the fundamental-mode transfer-function amplitude, a frequency-dependent viscous formulation becomes necessary to avoid overdamping the higher modes.
Rayleigh Mass damping therefore compensates for that inflation rather than identifying the physical mechanism of attenuation, and it does not imply that material damping decreases with frequency, which laboratory measurements do not support.
The conventional 1D incumbent, the frequency-independent formulation of \citet{PhillipsHashash2009}, is a different construction and is not the comparator in that study.
The conditions under which each is appropriate in a multi-dimensional setting remain open, as does the related calibration of the viscous damping, Rayleigh or otherwise, that supplements hysteretic dissipation at small strain \citep[e.g.,][]{Kwok2007, Stewart2008}; once scattering is modeled explicitly, the quantity that this viscous damping must represent is the small-strain material damping, which laboratory tests measure on intact specimens but which array records suggest may differ in situ \citep{Zeghal1995}; the apparent damping attributable to scattering is supplied neither by laboratory tests nor by conventional field characterization.

\section{Resolution and computational cost of the coupled simulation chain}\label{es:S4}
This section expands on the second limitation of the proposed paradigm in Section~6.3 of the main text, that deterministic regional simulations are presently credible to frequencies lower than the band over which SH1D biases are most pronounced.

The limitation is not fully characterized by frequency alone, and it is of two parts.
The first part is the minimum shear-wave velocity that a regional model resolves.
The leading regional demonstrations attain 10~Hz only with a minimum velocity of 500~m/s (Section~\ref{es:S5}), whereas the sites at which site response matters most possess near-surface velocities several times lower.
The cost of an explicit three-dimensional solution follows from its discretization. The grid spacing $h$ must scale with the ratio of the minimum shear-wave velocity to the maximum resolved frequency, $h \propto V_{s,\min}/f_{\max}$; the number of grid points then scales as $h^{-3}$ and, because the stable time step also scales with $h$, the number of time steps as $h^{-1}$, so that the total cost scales approximately as $h^{-4}$.
The DRM can be used to avoid this cost, since the low near-surface velocities need be resolved only within the local surficial subdomain, and the regional solution can supply the wavefield only at the minimum velocity of the exterior medium.
The binding requirement is therefore not a regional minimum velocity at the soil velocities of the site, but sufficient regional bandwidth at the minimum velocity of the rock or firm-ground medium in which the DRM coupling surface is placed.
This part of the present limitation is also expected to be resolved in the near future as computational capacity grows.

The second part is inelastic response, which compounds the demand. As stiffness degrades the propagating wavelengths shorten, and softening behavior introduces strain localization, so the spatial resolution required of the near-surface volume grows precisely where the material behavior is least tractable.
An interim route on the input side is to extend the high-frequency band of a hybrid broadband simulation to a random wavefield in frequency and horizontal slowness that can be supplied as DRM boundary motions \citep{Bradley2026hfdrm}, although a physically consistent high-frequency incident wavefield will ultimately require direct solution of the three-dimensional wave equation.

For these reasons the domain reduction method is a necessary part of the proposed chain.
It confines the fine resolution, the low velocities, and the constitutive complexity to a local subdomain measured in hundreds of meters, within a regional domain of tens of kilometers, and it permits the local analyses to be performed after, and largely independently of, the regional simulation, provided that the DRM boundary motions have been archived on a surface enclosing the local domain.
It also partitions the problem along the same boundary at which the research communities are partitioned.
The regional wavefield is computed with the explicit large-scale solvers of engineering seismology, and the near-surface response with the implicit, constitutive-rich formulations routinely employed in geotechnical earthquake engineering, two tool chains that have developed independently and are not realistically mergeable into a single code, with each partition executed by its respective disciplinary specialists \citep{McCallen2022, Kusanovic2023}.
The residual frequency limit, so partitioned, recedes annually, since small local events permit domains of tens of kilometers and maximum frequencies of 5--10~Hz with current resources.

\section{The maturity of the regional simulation capability}\label{es:S5}
This section gives the detail on the maturity of the regional simulation capability referred to in Section~6.1 of the main text.

Regional-scale physics-based wave propagation and geotechnical site response analysis developed over several decades as largely separate disciplines, with distinct literatures, software lineages, and notions of what constitutes validation.
They are converging upon what is increasingly a single computational object (Figure~5b), namely a domain that extends from the causative fault to the ground surface, and that is resolved at its shallow end, through coupling to a local model, at the scale of the near-surface soil column.
Explicit near-surface plasticity has been implemented directly within regional wave-propagation codes, in finite-difference form with Drucker--Prager plasticity \citep[e.g.,][]{Roten2014} and in finite-element form under idealized constitutive conditions \citep[e.g.,][]{Taborda2012}.
Such implementations do not, however, resolve the near-surface at the meter scale at which deterministically characterized geotechnical variability is represented.
Coupling of the DRM type, to local codes purpose-built for geotechnical response and now implementing the DRM directly \citep{Kusanovic2023}, is therefore argued to remain necessary, not least because it allows the local analyses to be computed after the regional simulation has been performed, consistent with site-specific near-surface data collection undertaken on a project-by-project basis.
The same convergence is under way in hazard analysis, where physics-based simulations already underpin probabilistic seismic hazard estimates in California and New Zealand \citep{Graves2011, Bradley2026cybershake}; for such estimates, three-dimensional site response coupled through the DRM is the natural counterpart of the one-dimensional host-to-target adjustment applied to empirical models \citep{Bradley2019, Kottke2026}.

The frequency limit of 3D physics-based regional simulation has risen to the point where it now overlaps the band of engineering interest.
The EQSIM framework has demonstrated an $M_\mathrm{w}$~7 Hayward-fault scenario resolved to 10~Hz with a minimum shear-wave velocity of 500~m/s and approximately 63 billion grid points, executed in under seven hours \citep{McCallen2022}.
Its subsequent maturation on GPU-accelerated exascale platforms has been framed explicitly as a transition of regional simulation from a ``heroic'' to a ``routine'' undertaking, with a San Francisco Bay Area testbed domain of $120 \times 80 \times 30$~km \citep{McCallen2024}.
Of equal importance to the frequency limit is the manner in which the wavefield is transferred.
DRM boundary motions \citep{Bielak2003} stored in compressed containers, with compression ratios of up to approximately 251, permit the entire near-surface volume of a regional simulation to be retained, so that a sub-volume may be extracted at any site selected after the simulation has been performed \citep{McCallen2022}.
This converts the incident wavefield from a quantity that must be assumed, or inferred from a borehole record in the manner critiqued in Section~4, into a quantity that is computed and archived.

The comparisons of three-dimensional and one-dimensional response that this capability enables constitute, in the authors' opinion, the strongest simulation-side complement to the array-side evidence assembled in Sections~3 and~4.
For a region of Istanbul, 57 physics-based broadband simulations of $M_\mathrm{w}$~6.5--7.2 North Anatolian scenarios, resolved to 8--12~Hz, were used to drive linear-elastic one-dimensional analyses at 2912 borehole-characterized sites, with the bedrock-level motions of the three-dimensional simulation applied as within motions on a rigid base, so that the coupling reproduces the downhole-as-input paradigm within the simulation \citep{Zhang2024}.
Roughly 90\% of sites exhibited larger response in three dimensions than in one, with mean amplification factors of approximately 1.4 for PGA and horizontal spectral acceleration ratios of approximately 1.35--1.40 at periods below approximately 1.4~s, and these ratios correlated with bedrock depth and only weakly with $V_{S30}$.
The authors attributed the discrepancy to basin effects and to inclined body waves and laterally propagating surface waves that the one-dimensional idealization excludes, and, because the soil columns were linear elastic and the result depends on the velocity and rupture models, the magnitudes should be regarded as indicative.
The sign and the systematic nature of the discrepancy, however, are difficult to dismiss.

A complementary and more diagnostic study evaluated linear-viscoelastic one-dimensional analysis against reference three-dimensional solutions for canonical shallow sedimentary basins, using 3159 effective downhole-array sites on a 500~m grid across four basin profile cases subjected to a 0--5~Hz $M_\mathrm{w}$~6.5 strike-slip rupture \citep{Huang2024}.
Horizontal motions were found to be reasonably captured to first order, whereas vertical motions were generally not reliably predicted, the one-dimensional idealization over-predicting the vertical component under inclined incidence because it cannot represent the refraction that diminishes the vertical component of inclined SV waves.
The finding of greatest consequence for the present argument concerns duration.
One-dimensional analysis driven by a within input produced motions of significantly longer duration than the true three-dimensional response, owing to waves trapped within the fixed-base column, while outcrop input under-predicted duration because basin-edge-generated surface waves are absent.
This is a simulation-side corroboration of the boundary-condition critique advanced in Section~4, obtained independently of any recorded array and free of the downgoing-wave inseparability that limits array-based diagnosis.
It further cautions that the frequent requirement for inflated soil damping cannot be attributed to unmodeled scattering alone, a qualification bearing directly upon the reinterpretation of damping multipliers developed in Section~5.2, since the optimal multiplier was found to depend upon the wavefield composition of both the input motion and the true response, and to be typically larger for the vertical component.

Coupled regional--local prediction has also been validated against recordings, if not yet in the vertical-array differential form proposed here.
The coupling of a hybrid broadband ground-motion simulation of the 2010--2011 Canterbury sequence with one-dimensional nonlinear site response at 20 stations across 11 events reduced both bias and site-to-site variability relative to $V_{S30}$-based empirical amplification, most markedly at the fundamental frequency of atypically soft sites \citep{delaTorre2020}.
The approach has since been extended to 38 sites and 213 small-magnitude events in Canterbury and Wellington, including square-root-impedance-based adjustments, and found further site conditions, among them relatively stiff sites with high-frequency resonances, at which the SH1D-based adjustment improved on the empirical approach \citep{Kuncar2025b}.
That treatment was sequential, with the site adjustment applied to the regional solution after the fact; the transfer of the regional wavefield into a local high-fidelity model through the domain reduction method is the further step that the paradigm requires.
The complementary half has been demonstrated at the array scale.
The three-dimensional transfer-function predictions of \citet{Hu2021} agreed markedly better with the empirical transfer functions than one-dimensional predictions from the same profiles, raising the variance reduction from 0.64 to 0.85 at Garner Valley and from 0.35 to 0.50 at TKCH05 (0.86 with a simplified profile), a site that \citet{Thompson2012} had found no adjustment of the velocity profile could reconcile.
Their plane-wave input from a deconvolved outcrop record is the one element that the present proposal replaces.

\bibliographystyle{abbrvnat}
\bibliography{../references}